\documentclass[fleqn,10pt]{wlscirep}
\usepackage[utf8]{inputenc}
\usepackage[T1]{fontenc}
\usepackage{cleveref}
\usepackage{lineno}
\usepackage{float}
\usepackage{multicol}
\usepackage{siunitx}
\usepackage{csquotes}
\usepackage{tikz}
\usepackage{xpatch}
\usepackage{pgfplots}
\pgfplotsset{compat=newest,compat/show suggested version=false}
\usetikzlibrary{
arrows.meta,
automata,
backgrounds,
calc,
chains,
decorations.pathmorphing,
decorations.pathreplacing,
decorations.text,
fit,
matrix,
mindmap,
patterns,
positioning,
shapes,
shapes.multipart
}

\tikzset{edge from parent/.style={draw,very thick}}

\makeatletter
\newcommand{\subtitle}[1]{\gdef\@subtitle{#1}}
\newcommand{\@subtitle}{}
\xpatchcmd{\@maketitle}
{\@title\par}
{\@title\par\vskip 6pt {\LARGE\mdseries\@subtitle\par}}
{}{}
\makeatother

\title{Revealing Structure in Movement Variability: A Multi-Domain Analysis of Human Upper-Limb 3D Transport Trajectories}
\subtitle{Examination of Human Hand Motion Trajectories and Their Variability in 3D Center-Out Transport Tasks}

\author[1,2,3]{Tim Sziburis}
\author[2,4]{Susanne Blex}
\author[1]{Tobias Glasmachers}
\author[2]{Ioannis Iossifidis}

\affil[1]{Institute for Neural Computation, Ruhr University Bochum, 44801 Bochum, Germany}
\affil[2]{Institute of Computer Science, Ruhr West University of Applied Sciences, 45479 Mülheim an der Ruhr, Germany}
\affil[3]{Faculty of Electrical Engineering and Information Technology, Ruhr University Bochum, 44801 Bochum, Germany}
\affil[4]{Faculty of Physics and Astronomy, Ruhr University Bochum, 44801 Bochum, Germany}

\begin{abstract}
Human movement variability is often treated as noise, yet it reflects structured and intrinsic properties of motor control. This study investigates the structure of variability in 3D hand trajectories during center-out transport tasks. We analyzed motion capture data from 31 participants performing repeated object transport movements to nine spatial targets. While trajectories exhibited classical bell-shaped velocity profiles, systematic deviations from expected straight-line paths emerged, particularly for central and outer targets, reflecting tilted movement planes. Velocity profiles further revealed consistent asymmetries, with predominantly positive skewness (faster velocity increase than decrease) in right-handed participants and opposite behavior in a left-handed participant. To quantify movement trajectory variability, we introduce a multi-metric framework to characterize variation within individuals across repeated trials as well as between different spatial targets, aiming to identify the stochastic separability of movements towards varying directions. A highly discriminative representation was achieved by integrating a static measure, representing the movement plane (angle), and a dynamics measure, representing the maximum velocity. Incorporating the asymmetry of the velocity profile further increased average separability from 72.6\% to 76.4\%. Notably, while movement patterns differed across targets, within-subject variability remained consistent for most participants, suggesting stable individual movement signatures. These findings reveal structured regularities in 3D movement variability and demonstrate that compact, interpretable metrics can capture both general and individual characteristics of human movements. The proposed work provides a foundation for generative modeling of motion, as well as for applications in motor assessment, rehabilitation, and robotics.
 \end{abstract}
\begin{document}

\flushbottom
\maketitle
\thispagestyle{empty}

\section{Introduction}
Human movement is inherently variable: no two repetitions of the same action are identical. Rather than reflecting error, this variability is a fundamental property of motor control, capturing the adaptability and flexibility of the human motor system. Understanding its structure is therefore essential for explaining how movements are generated, controlled, and refined. However, despite extensive research, there is no consensus on how to quantify movement variability in a way that is both interpretable and informative, particularly for three-dimensional tasks. Recognizing movement variability as a fundamental key to understanding human motion, this study aims to develop a practical metric for its quantification.

Movement execution variability -- defined as \enquote{the intentional and unintentional adjustments of the body between repetitions within the same strategy}\cite{Cowin2022} -- can be examined across individuals and across task conditions. A central challenge lies in comparing such variability across movements that differ in spatial direction. We therefore ask how movement variability can be compared quantitatively and qualitatively when trajectories are normalized to a common reference frame. Which measures can characteristically describe variability: for differentiation towards movement disorder level or rehabilitation status; and for the determination of a movement profile to represent the features and properties of a single person? Such movement profiles can then also be generalized and compared between persons.

To this end, we analyze three-dimensional human motion trajectory data captured during hand object transportation tasks.The double-blind randomized experiments were conducted with 31 subjects for nine targets positioned equidistantly from the same starting position on a semi-circle. The dataset was previously published\cite{handmotioncatalog}.

In general, trajectories express the solutions of differential equations. In the scope of this work, trajectory refers to equations of movement, describing the course of position and its derivative over time. The examined transport trajectories describe a specific form of reaching or goal-directed aiming movement, namely when transporting an object from a start to a target location. In this point-to-point task, the transportation is understood as the combination of a first reach-to-grasp movement, the grasping of the object itself, followed by transporting the object and reaching towards a target position, before positioning it at the target. For this study, we measured the movement trajectories during the time of transporting the grasped object, i.\,e., without consideration of grasping activity.

\begin{figure}[h]
\centering
\scalebox{0.85}{
\begin{tikzpicture}[
    node distance=1.6cm,
    every node/.style={
        draw,
        rounded corners=6pt,
        align=center,
        minimum width=3.6cm,
        minimum height=1.15cm,
        font=\small
    },
    arrow/.style={->, thick}
]

\tikzstyle{input}=[fill=gray!15]
\tikzstyle{concept}=[fill=blue!12]
\tikzstyle{pattern}=[fill=purple!12]
\tikzstyle{method}=[fill=green!12]
\tikzstyle{property}=[fill=green!20]
\tikzstyle{result}=[fill=orange!18]

\node[input] (traj) {
\textbf{3D center-out trajectories}\\
from optical motion-capture system
};

\node[input, right=45mm of traj] (variability) {
\textbf{Structure in}\\
\textbf{movement variability}
};

\node[concept, below=25mm of $(traj)!0.5!(variability)$] (characteristics) {
\textbf{Movement variability}\\
\textbf{characteristics}
};

\node[pattern, below left=25mm of characteristics] (patterns) {
\textbf{Person-independent}\\
\textbf{patterns}\\[2mm]
Bell-shaped but skewed\\
velocity profile\\
Non-straight paths
};

\node[method, below right=25mm of characteristics] (metrics) {
\textbf{Multi-metric}\\
\textbf{representation}
};

\node[property, below left=18mm of metrics] (static) {
\textbf{Static properties}\\[1mm]
Movement plane
};

\node[property, below right=18mm of metrics] (dynamic) {
\textbf{Dynamic properties}\\[1mm]
Maximum velocity\\
Skewness
};

\node[result, below=32mm of $(static)!0.5!(dynamic)$] (signature) {
\textbf{Stable individual}\\
\textbf{movement signatures}\\[1mm]
High separability of targets (>76\%)
};

\node[result, below=18mm of signature] (applications) {
\textbf{Applications}\\[1mm]
Motor assessment\\
Rehabilitation\\
Robotics
};

\draw[arrow] (traj) -- (characteristics);
\draw[arrow] (variability) -- (characteristics);
\draw[arrow] (characteristics) -- (patterns);
\draw[arrow] (characteristics) -- (metrics);
\draw[arrow] (metrics) -- (static);
\draw[arrow] (metrics) -- (dynamic);
\draw[arrow] (static) -- (signature);
\draw[arrow] (dynamic) -- (signature);
\draw[arrow] (signature) -- (applications);
\end{tikzpicture}
}
\caption{Conceptual overview of the proposed framework.}
\label{fig:overviewTikz}
\end{figure}
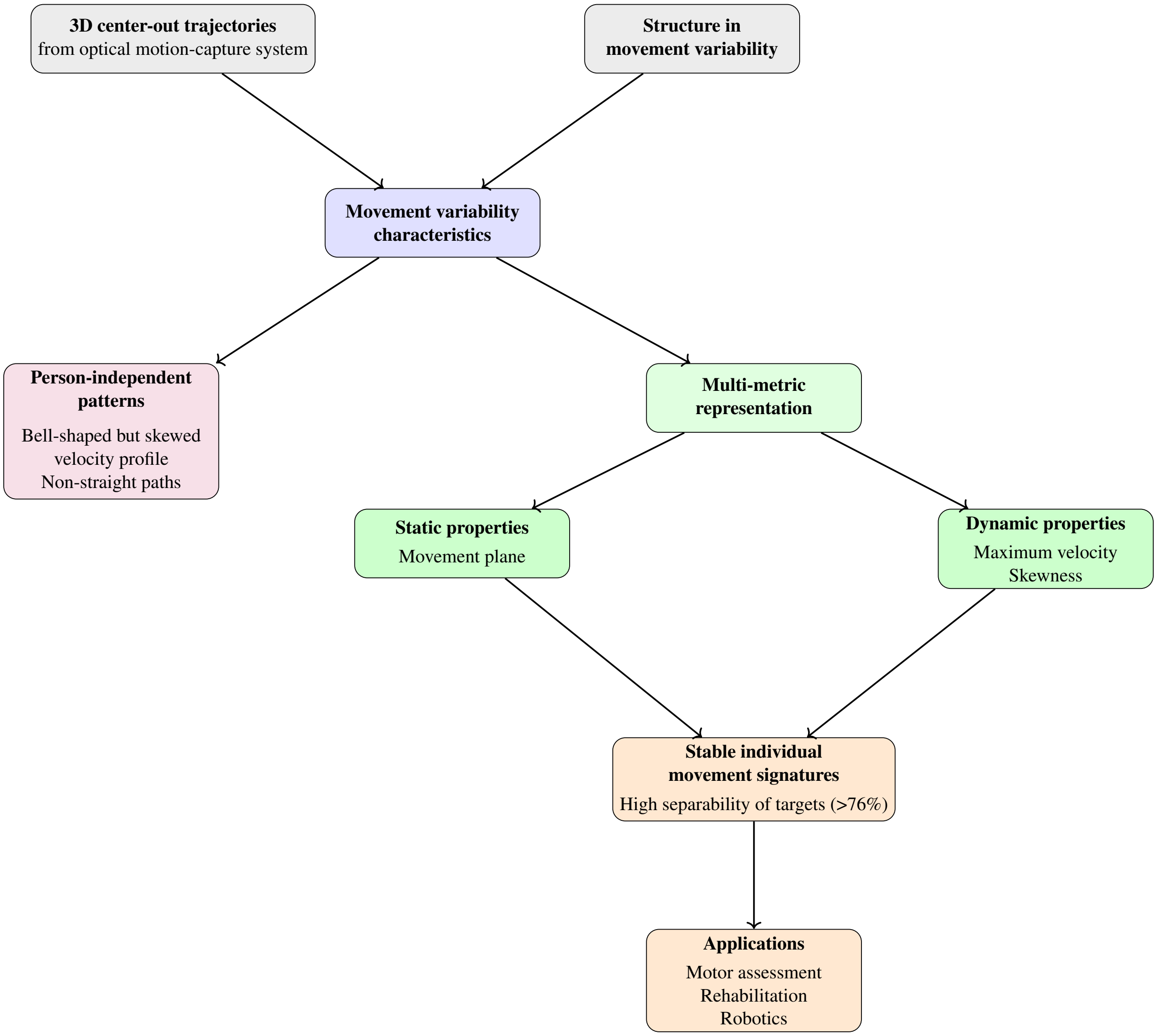

On the basis of the presented movement trajectory dataset, we explore measures of trajectory specifics which are independent of the directly measured target location for each task and focus on common properties shared between all target movements (static and dynamic). The appropriateness of these measures regarding separation of direction (targets) will be examined by analytical and stochastic methods. In addition to the development of the means and medians of the quantities, it will be investigated how their variance develops in relation to direction. 
The most promising trajectory properties in terms of how well they can distinguish movements will be put together to create a foundation for modelling the differences between people's movement patterns in the future. An overview of our work is given in \cref{fig:overviewTikz}.

\subsection{Motivation}
Despite decades of research, the complexity and adaptability of human movement continue to present fundamental questions for neuroscience, biomechanics, and robotics. As humans usually interact effortlessly with their environment via reaching, grasping, and manipulating objects in three-dimensional space, the central nervous system orchestrates a variety of variables to ensure continuous, precise, and reliable outcomes. 

Understanding the sources and structure of variability in these movements is not only of theoretical relevance for deciphering the neural and biomechanical principles underpinning motor control, but also carries practical significance for the development of rehabilitation protocols, advanced prosthetics, and intelligent robotic systems. Examining how the nervous system manages and adapts to fluctuations in execution, task demands, and environmental context provides a foundation for innovations across clinical, engineering, and basic research domains.

Variability is an inevitable part of studying human movement. During the acquisition of a movement skill, the variability of trials tends to decrease with more repetitions; still, variability is not to be regarded as an unnecessary error, but poses a natural part of movement. This is particularly well illustrated by the fact that extraordinarily skilled and refined movements are typically accompanied by an increased coordinative variability. 
Though, there is not one defined measure of variability, but a multitude of measures which capture different aspects of the movement. The analyses of different studies\cite{Stergiou} support the idea that there is an optimal range in which healthy movements lie, while deviating from this range in terms of increased or decreased variability might hint at pathological movement.

These challenges highlight the need for compact and meaningful descriptors that capture the structure of variability in human movement. In this work, we address this problem by developing a practical metric for quantifying variability in three-dimensional hand transport tasks, with the aim of enabling systematic comparison across movements, directions, and individuals.
 \subsection{Background and Context}

Over the past decades, numerous studies on hand and arm reaching movements in neuroscience, psychology, and physiology have revealed consistent regularities in spatial and temporal domains. In the following, we place our work in this context by summarizing key findings and invariants across different levels of movement generation.

\subsubsection{Neural Correlates of Movement}
First experimental findings by Georgopoulos et al. showed the activation of specific direction-coded neuron populations in the motor cortex during the execution of two-dimensional \cite{georgopoulos_relations_1982} and three-dimensional\cite{georgopoulos_neuronal_1986,georgopoulos_primate_1988} primate reaching behavior. Later studies with two-dimensional tasks provided additional evidence for motor cortex correlates of velocity\cite{schwartz_motor_1993,moran_motor_1999} and acceleration\cite{ashe_movement_1994}, although less prominent.

While neural variability plays an important role in these mentioned studies -- and motor variability appears on all levels of movement generation --, in the scope of this work we will not particularly target neural or neuromuscular space, but examine the space of task execution. Our primary objective is to identify markers which bear the potential to differentiate between healthy and pathological movements. Thus, in the following, established regularities of movement execution itself are addressed.

\subsubsection{Lower Order Patterns}
Previous studies pointed out several stereotypical characteristics and regularities in the space of task execution (task space, operational, behavioral, extrinsic, or end-effector space), while joint space usually exposed higher variability. Invariants are assumed to be associated with increasing the efficiency and robustness of motor planning and therefore the reduction of computational demands regarding the central nervous system. Selected findings will be presented in the following. 

Fitts (1954) first showed the logarithmic variation of movement time with amplitude and precision requirements\cite{fitts_information_1954}, known as Fitts' law\cite{kelso_nature_1979}. With increasing motion speed, movements became more variable.

By proposing the two-thirds power law\cite{lacquaniti_law_1983} of the motor control system, a mathematical description of the relation between curvature radius of positional course and angular velocity could be formalized utilizing data from drawing movements. As a generalization of the two-thirds power law, this approach could be extended to other movements by relating curvature and tangential velocity, additionally incorporating parameters such as a variable dependent on age or motor control development\cite{viviani_developmental_1991}. Also, a cortical representation of this psychophysical relation could be found \cite{schwartz_direct_1994}. An extension of the power law to three-dimensional scribbling movements was proposed by Pollick et al. (2009), introducing an additional multiplicative term of torsion to the power of one-sixth\cite{pollick_three-dimensional_2009}. This is generalized to (constrained and unconstrained) curvature-torsion power laws, later discussed in consideration of instantaneous speed-shape covariation\cite{maoz_complex_2009}.

Another typical property of voluntary movements which could be singled out is isochrony, generally describing the relation between velocity and linear extent in a way that overall movement time stays constant. This movement principle, which is thought to be a shared feature of independent motor control systems, could be shown for drawing closed patterns like ellipses\cite{viviani_relation_1983}.

Morasso (1981) observed straight-line paths as well as isochronal and single-peaked curves of tangential velocities in planar reaching movements from and to differing points. Besides this consistency in task space, there was a substantial variability in the joint angles across different movement directions. This supported the hypothesis of spatial control (desired hand path in extrinsic space) rather than joint or muscle space control\cite{morasso_spatial_1981}.

Later, the author determined for three-dimensional motion if a possible segmentation of velocity profiles and a coupling between curvature and velocity is evident in the same way as for two-dimensional movements\cite{morasso_three_1983}. Point-to-point movements exposed planar position courses, bell-shaped velocity profiles, as well as a dependence between velocity and curvature with segmented characteristics for velocity, curvature, and torsion.

\subsubsection{Motor Control}
Movement variability is expected to emerge as a consequence of the underlying motor control processes. Relevant studies are introduced below.

Messier and Kalaska (1999) calculated ellipses for the distributions of those spatial points where maximum velocities and accelerations appeared\cite{Messier1999}. For planar movements with varying distances towards five directions, it could be shown that high variability in these earlier kinematics points could still lead to higher endpoint accuracy. Again, the major axes of the ellipses aligned with movement directions, and this variability grew with increasing target distance. In the case of maximum velocity and acceleration (and contrary to endpoint position), the same relation was found for the directional angular variabilities represented by the ellipses' minor axes. With that, they concluded that endpoint precision also depended on online corrections, combining pre-determined feed-forward planning and feedback control with adjustments made particularly in timing during each exertion. Movement direction and extent might be controlled simultaneously over time.

A later study by Osu et al. (2016) also looked into the interplay between feed-forward planning and feedback control in 2D reaching tasks with via-points\cite{osu_practice_2016}. They examined and could model that with progressing practice of a movement task, a nominal trajectory is generated and refined, while around constraints, and even more, in regions of peak velocities variability was decreased. This would mean a learning-related combination of optimal-feedback control (as, for example, proposed for minimizing costs via motor variability in the dimensions relevant to the task\cite{Todorov2002}) with convergence towards planned feed-forward trajectories which are gradually improved.

To address characteristic motion properties in modelling concepts, movement trajectory generation was found to be subject to objective functions fulfilling different optimization concepts, providing certain explanations for reaching behavior. An early overview on the applicability of such principles to skilled movements was given by Nelson (1983)\cite{nelson_physical_1983}; a later review was published by Todorov (2004)\cite{Todorov2004}.

Another approach to explain regularities and invariances of trajectory formation was proposed by Bennequin et al. (2009). They trace back characteristics of movement timing and composition in drawing to geometrical invariance using Euclidean, equi-affine, and full affine geometry transformations\cite{bennequin_movement_2009}.

\subsubsection{Movement Variability}
As already partially mentioned regarding movement variability, various linked aspects have been the subject of research, which will be presented in the following.

Churchland et al. (2006) examined the fluctuation of neural activity to describe the sources of variability of two-dimensional point-to-point movements of monkeys\cite{Churchland2006}. They showed that more than half of the behavioural variability was not constituting in neuromuscular connections during the execution of movement (peripheral or execution noise), but instead before, that is, during motor planning and preparation as neural activity (central or planning noise).

Zhao et al. (2021) quantified movement variability by means of muscle synergies determined as muscle activation patterns from non-negative matrix factorization on EMG data\cite{biomimetics6040063}. They concluded that this method can both capture intra- and inter-subject effects, while there seem to be shared synergy modules. The variability between trials was lower than between subjects for the examined quantities, such as the number of synergies.

\subsubsection{Transferability to 3D Motion}
Historically, studies on movement patterns have primarily focused on two-dimensional analyses, while investigations involving three-dimensional movement remain limited. Still, a number of studies to discover and understand properties of upper-limb three-dimensional motion -- although with differing reaching set-ups -- were also conducted over the years, as exemplarily presented in the following.

Marteniuk et al. (1987) examined the differences between varying conditions (object properties, pointing vs. grasping, throwing vs. placing) and came to the conclusion that higher complexity or precision constraints led to longer deceleration phases and higher curvature of trajectories\cite{Marteniuk1987} (speed-accuracy trade-off), reinforcing adaptive motor planning. Further, peak velocity timing essentially influenced trajectory shape as a main factor.

Klein Breteler et al. (1998) showed task-space planarity of movements as well as bell-shaped velocity profiles, increasing curvature with increasing velocity, and correlations with joint-space coordination, interpreted as results of intertwined optimization schemes, letting them assume that there is no independent control of task- and joint- space\cite{KLEINBRETELER199837}.

Grimme et al. (2012) conducted hand transportation experiments with ten participants without known movement disorders to investigate regularities of naturalistic motion behavior\cite{grimme_naturalistic_2012}. Human arm movements for transporting a cylindrical object were systematically captured while they varied various parameters of the experimental set-up, such as transport distances, angles, and heights. A second experiment with five participants also included differently positioned obstacles. They analyzed specific invariants and properties of such motion, including isochrony, planarity, and the decomposition of movements into a transport and a lift/descend primitive. Based on extended datasets gathered in further experiments\cite{Grimme2015}, the authors later also described an obstacle-dependent primitive. They could differentiate between global and local isochrony (constant overall time for differing path lengths vs. constant times for segments of movements, representing the dependence of local velocity on the local geometry of the path) and also described path planarity.

While the latter mentioned study comprised examinations in 3D, it especially focused on movement alteration depending on obstacle configurations. In our work, we focus on the fundamental level and do not consider obstacles, but particularly examine the dependence on center-out target positioning. Regarding variability research, we aim at quantifying the variance of movements via finding characteristic measures that can represent a trajectory by single values. Those are meant to be compared by basic statistical examinations to understand motion variability. Presented studies instead often looked at variability and precision over time.

 \section{Methods}\label{methods}

This study aims to explore properties of transport movements with special regard to the motion variability when reaching towards different locations. This section first describes the center-out transport task and the motion-capture data used for analysis, before the postprocessing steps are described. Based on the prepared trajectories, we define a set of interpretable measures that characterize both spatial structure and movement dynamics. These include static descriptors of path geometry, such as fitted movement-plane angle and path amplitude, as well as dynamics descriptors derived from the velocity profile, including maximum velocity and skewness. Those will be the focus of the applied methods, such as stochastic tests, which are specified in this section.

\subsection{Center-Out Transport Experiment and Dataset}
\label{sec:experimental_setup}

The analysis is based on the Ruhr Hand Motion Catalog of Human Center-Out Transport Trajectories Measured Redundantly in 3D Task-Space, involving 31 participants without known movement disorders. The dataset and the underlying protocol were previously published in Scientific Data\cite{handmotioncatalog}. For further details on the experiment, data preprocessing such as applied filtering mechanisms, and technical validation, we refer to this previous publication.

The original measurement setup combined a state-of-the-art optical motion-capture system with a portable inertial measurement unit (IMU). In the present study, only the data from the stationary system are utilized, captured at a sampling rate of 250\,Hz.

\begin{figure}[ht]
	\centering
	\includegraphics[width=0.4\linewidth]{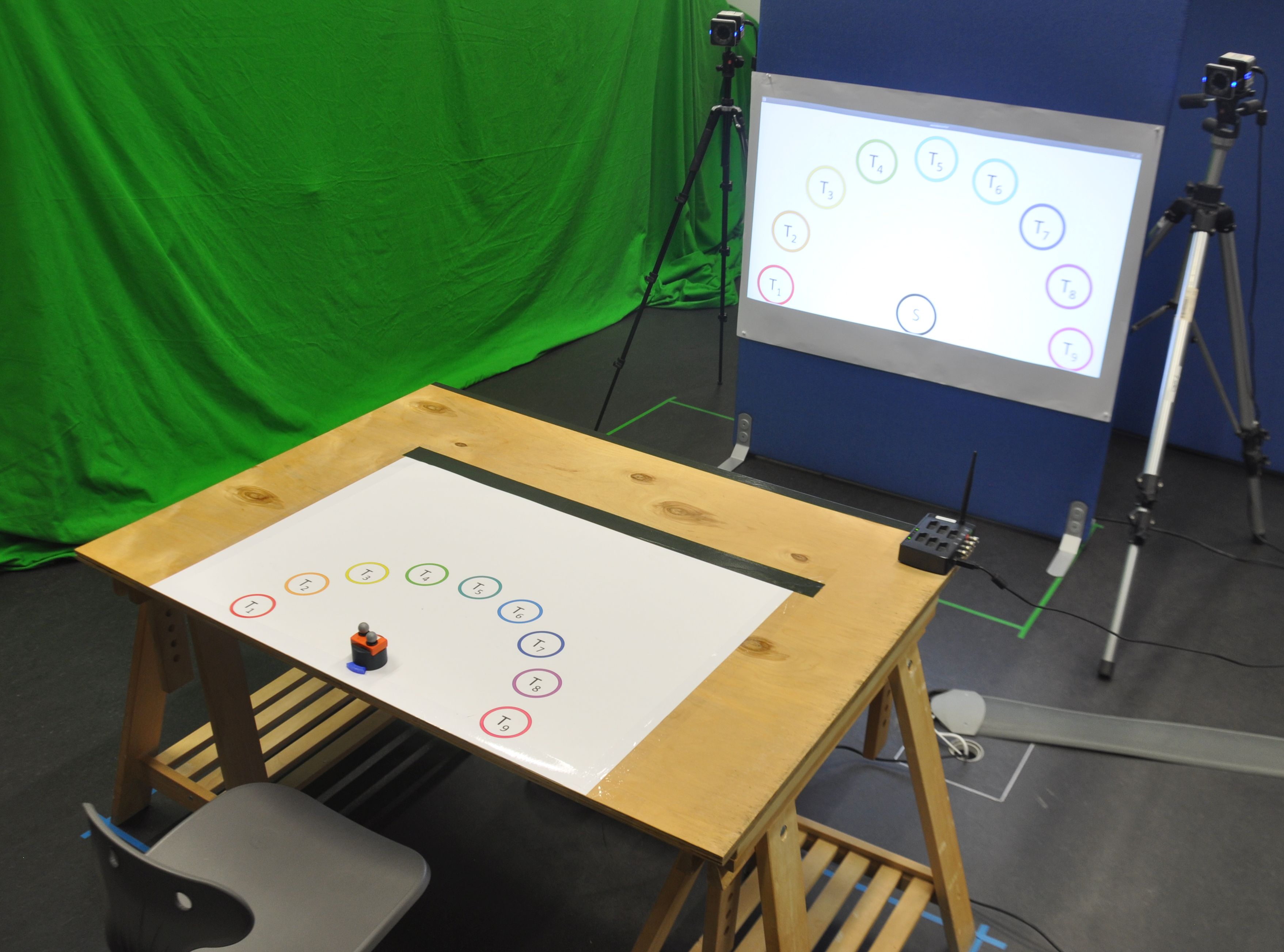} \hspace{0.5cm}
	\includegraphics[width=0.5\linewidth]{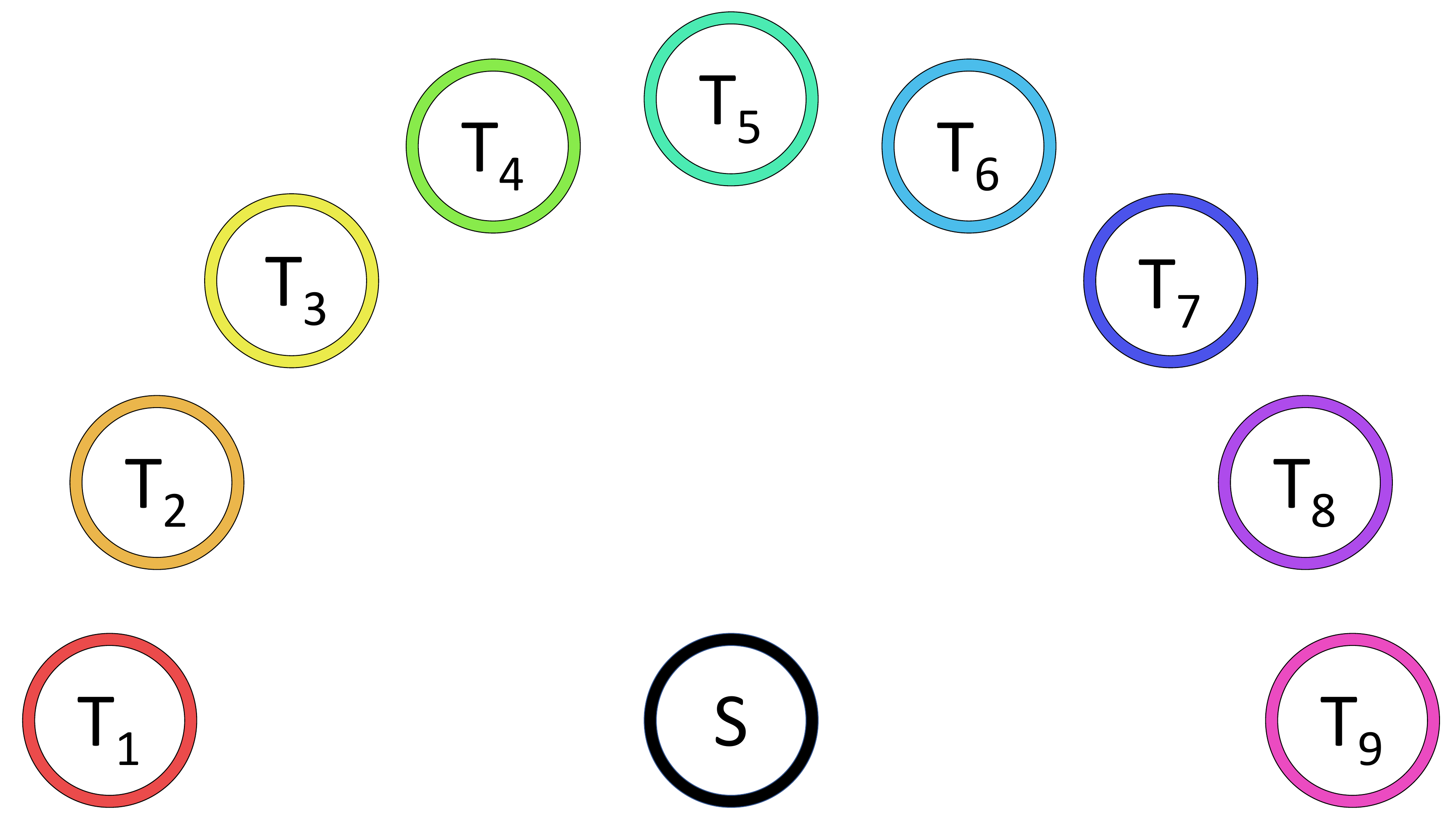}
	\caption{Experimental set-up and semi-circle composition of the targets for the center-out tasks. While seated, the participants were asked to perform 3D transportation tasks to one of nine randomized target locations (10 per target) after an acoustic start signal, visually announced in the projection.}
	\label{fig:setup}
\end{figure}

The experimental setup and target arrangement are shown in \cref{fig:setup}. After providing written informed consent, participants were seated in a standardized manner. They were instructed to three-dimensionally transport a cylindrical object from a central start position to one of nine predefined targets arranged on a semi-circle with a radius of 25\,cm (center-out). The targets were presented in randomized order. Ten trials were performed per target, resulting in 90 trials in total. 

As an example, the measured trials of one participant are visualized in \cref{fig:palm}. The targets and the start position lay on the Cartesian x-y-plane (tabletop), while the z-axis describes the height orthogonal to the tabletop.

In the context of this work, the targets that are lying on the opposite side of the body relative to the used hand are defined as contralateral targets, while ipsilateral targets describe those on the same side. Usually, the behavior between the left and the right hand is assumed to be center-mirrored between targets 1--9. Thus, the terms of ipsi- and contralateral targets are convenient for generalized conclusions.

\subsection{Trajectory Coordinate Normalization}
For most examinations, the data were rotated around the z-axis so that the individual straight line from the start to the particular target position equals the y-axis of the Cartesian coordinate frame. The z-values were not altered and still correspond to the heights vertical to the tabletop. The rotation was applied to establish comparability between the movements to differing targets by compensating for the target location information itself.

After this transformation, the main transport direction was aligned with the y-axis, while deviations in the x-direction represented deflections relative to the direct start-to-target path.

For these rotations, the individual exact target position of each trial was taken into account. In this way, it was circumvented that idiosyncratic movement characteristics were cleared out, or that alignment errors appeared through averaging or normalization. Similar rotational normalizations were applied in previous studies\cite{grimme_naturalistic_2012,Gordon1994}.

\subsection{Preparation: Movement Phase Segmentation and Planarity}\label{ref:methods_torsion}

Motion planarity plays an essential role in the characterization of movements as given in the data. The fitting of movement planes will be discussed in subsequent sections.

Besides residual measures of plane fitting, the extent of planarity can be assessed by the calculation of trajectory torsion. While plane fitting residuals would solely represent a static property, torsion considers dynamic properties, i.\,e., the twisting movement of the curve out of the plane in different directions. In the context of this work, the torsion $\tau_t$ at time $t$ was computed based on the time derivatives of the positional curve $p$ (velocity $\dot{p}$, acceleration $\ddot{p}$, jerk $\dddot{p}$) at time $t$ as follows (normalized by the square of the Euclidean norm $||\dot{p}\times \ddot{p}||$):

$$\tau_t = \frac{(\dot{p} \times \ddot{p}) \times \dddot{p}}{||\dot{p}\times \ddot{p}||^2} $$

\begin{figure}[h]
	\centering
	\includegraphics[width=0.5\linewidth]{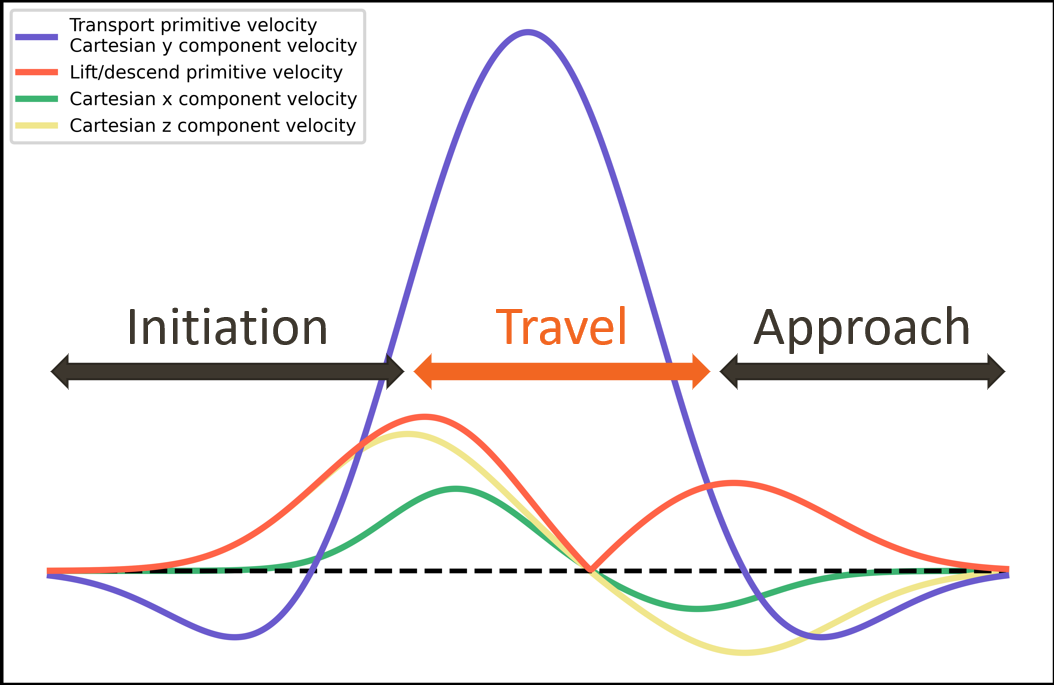}
	\caption{Schematic representation of a typical velocity curve and the separation into motion phases. Based on the decomposition of rotated movements into primitives, the trajectories are split into an initiation, travel, and approach phase. In the travel phase, delimited by the maxima of the transport primitive velocity (after rotation, this corresponds to the Cartesian y velocity), curve torsion is minimal, representing planarity.}
	\label{fig:movementPhases}
\end{figure}

Since previous work showed that planarity of movement was most precisely given during the middle phase of movement, for the analysis of fitted planes, the following separation of phases is introduced as illustrated in \cref{fig:movementPhases}: initiation, travel, and approach phase.

Using the maxima velocities of the lift/descend movement component proved to be a reliable and reproducible method to define the limits of the three movement phases. Those maxima correspond to the turning points of the lift/descend position course. This component was described as a motion primitive by Grimme et al. (2012)\cite{grimme_naturalistic_2012}. If the data are rotated in the way described above, this lift/descend component can be calculated as the hypotenuse of the Cartesian x and z velocity components. The other component, namely the transport primitive, is then identical to the Cartesian y-velocity component.

 \subsection{Trajectory-Level Measures}\label{methods_quantities}
Our final objective is to identify key movement properties that can reliably capture both global and nuanced aspects of trajectory variability in three-dimensional hand transport tasks. Generally speaking, human motion variability could be quantified by basic statistical measures over time. We aim at finding single measures to represent trajectories as a whole. The approach guiding our investigation also addresses basic movement properties such as the geometry of paths (static properties) and timing behavior (dynamics properties).

By systematically examining the selected quantities, we intend to establish robust, interpretable metrics that not only facilitate quantitative comparisons across movements and individuals, but also enable the profiling of subject-specific motor behavior. The following subsections introduce the chosen analytic perspectives, beginning with geometric aspects of trajectory planarity, and integrating higher-order movement descriptors.

When distinguishing between the given targets of the center-out task, we also evaluate how the chosen measures could be interpolated between targets for arbitrary directions on the semi-circle. This will be visualized by polynomials of that degree, from which increasing the degree would not fundamentally increase fitting performance anymore (less than halving).

\subsubsection{Static Measures}
For the first group of measures, aspects of time dynamics were not taken into consideration. They represent solely static characteristics:

\paragraph{Fitted Plane Angle} \label{planes_angle_phases}
Based on the finding of motion path planarity for target-aimed movements, the angles of fitted planes will be examined as a main property. Best separability results were achieved for fitting the plane during the travel phase, or between the times of the movement exceeding 30\% of the maximum velocity and falling under 30\% again.

The motion planes were determined by plane fitting using singular value decomposition of the centered trajectory points. From the left orthogonal matrix as a result of the decomposition, the first two column vectors span the fitted plane, while the third column corresponds to the normal vector. 

To determine the angle of the fitted plane, the zero angle was defined in a way that it describes the vertical plane. Viewing towards the positive y-direction, angles to the right (mathematically positive around the y-axis) got a positive sign; those to the left (mathematically negative around the y-axis) a negative sign.

As an alternative for the plane angle itself, we consider the position deflection in x-direction (with respect to the y-axis as the main transport direction) at the time point with maximum velocity. This represents a similar quantity, as a plane can be fully described by a line and a point, although the fitted plane to all points is supposed to better represent the overall motion.

\paragraph{Path Amplitude}
The amplitude is a common means to characterize path properties. Here, it is calculated as the maximum Euclidean distance between the y-axis and the curve. This perpendicular describes the maximum deflection of the movement path. 

\subsubsection{Dynamics Measures}
To additionally capture timing properties, the second group of considered measures consists of dynamic characteristics regarding velocity:

\paragraph{Velocity Profile Asymmetry: Skewness}
Previous work motivated that the symmetry or deviation from symmetry of velocity curves could be a metric to quantify hand movement trajectory variability\cite{symmetry}. We examine this property by determining the skewness. Usually, this shape property is utilized in the context of data distributions to characterize their symmetry. A value of zero means an ideal normal distribution, while positive numbers describe more weight in the right tail of the distribution, and vice versa for negative values.

The measure of skewness is applied to the transport velocity component (i.\,e., the Cartesian y-component). This velocity primitive exposes a nearly symmetrical bell-shape. By treating the transport component of velocity like a probability distribution, the skewness could be calculated as the Fisher-Pearson coefficient of skewness. The left and right borders for extraction of the bell-shape to analyze were set as those points where the transport velocity curve over time falls below 30\% of the maximum. However, we do not calculate the skewness by analyzing the full range between velocity borders, but by solely taking the time values at these borders into account. The skewness is then calculated from the distribution of three time values: the one where 30\% of the maximum is reached for the first time, the one where the maximum transport velocity is reached, and the one where it falls under 30\% again. For symmetry analysis, both ends of the curve have to provide the same baseline velocity. The concrete relative border of 30\% maximum velocity was heuristically determined by maximizing the proportion of significant differences between targets per person.

\paragraph{Further Dynamics Properties}
Besides curve symmetry as a dynamics property, further velocity measures were considered as potentially characteristic for the differentiation between tasks. The following properties were determined and analyzed, each regarding total, transport, and lift/descend velocity:
\begin{itemize}
	\item velocity at the beginning of the travel phase (characterizing the transition from initiation to travel movement),
	\item velocity at the end of the travel phase (characterizing the transition towards the approaching movement), and
	\item maximum velocity of the whole movement (as a feature of overall dynamics).
\end{itemize}

As an alternative approach to similarly characterize overall dynamics, we also considered a movement time metric. We defined this as the duration between the movement exceeding 30\% of the maximum velocity and falling below 30\% again, as these borders were also applied for symmetry determination.

\subsection{Stochastical Variability Analysis}
Following the presentation of key quantities used to characterize transport trajectories, an examination of variability within the collected movement data is conducted. This section assesses and compares the methods to evaluate the extent of motion variability both within and between experimental conditions, focusing on how the degree of variation reflects individual motor strategies and the distinctiveness of movement directions.

To explore the appropriateness of the introduced measures to quantify movement variability, selected statistical tests with a consistent significance level of $\alpha=0.05$ were conducted.

Two-way ANOVAs were carried out regarding the two factors participant and task (and their interaction) for each variability measure to find out if there are significant differences between at least two groups. This was followed by simple main effects analysis. 

The visual inspection of the quantile-quantile plots of residuals for the particular examined quantities confirmed that normality can be assumed. The sample sizes within the groups were considered equal (with exceptions only for excluded trials of bad data quality, as declared in \cite{handmotioncatalog}).

Also, the development of variance of the specific trajectory measures across target direction was stochastically analyzed. By means of Levene's tests on homoscedasticity, it was determined whether there is a statistically significant difference between the variances for the different targets of an individual person. Levene's test represents a one-way ANOVA on the absolute differences between the values and their group means.

To find out how the variability measures differed between the movement to varying targets for individual participants, Tukey HSD tests were conducted as post hoc analysis. For each participant, hand, and measure, all pairwise target comparisons were evaluated. With nine targets, this resulted in 36 comparisons per participant and hand.

In order to illustrate the results from the post hoc tests, the pairwise comparisons were depicted in binary triangular matrix plots. These visualize significant differences (dark colors, $p<0.05$) and non-significant differences (light colors, $p\geq0.05$) to point out the general structure of separability between differing configurations. The proportion of significant test results relative to the number of comparisons, calculated over all participants for a single variability measure, is described as the ratio of differentiation significance (separability ratio).

\subsection{Handedness}
The present study is suited to examine effects of handedness, since the setup is symmetrical and left and right hands are measured.

The handedness laterality has been determined by means of the 10-item Edinburgh Handedness Inventory (EHI), extended by preferred foot and eye, as originally proposed by Oldfield\cite{oldfield_assessment_1971}, and translated to German for the study participants.

\begin{figure}[H]
	\centering

	\includegraphics[width=0.6\linewidth]{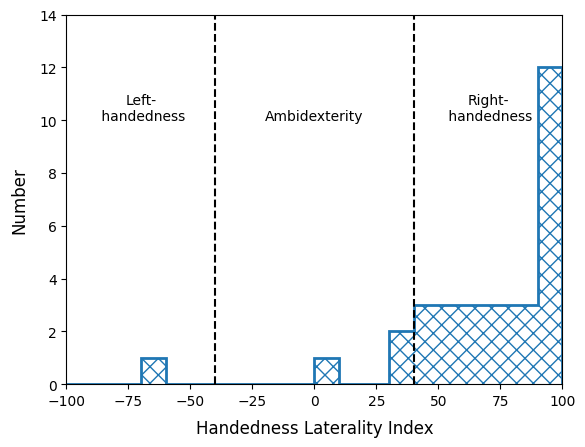} \caption{Histogram of EHI scores. The handedness laterality was determined for all participants by means of the 10-item EHI questionnaire. Cut-off scores for right- and left-handedness were set to $\pm 40$.}
	\label{fig:handedness}
\end{figure}

\Cref{fig:handedness} shows a histogram of the resulting handedness laterality indices for the study participants. The borders depicted for right- and left-handedness are a laterality index of $\geq 40$ and $\leq -40$, respectively.

Regarding these borders, many different definitions were introduced in literature, including 0 from the original work until $\pm100$ for a very strict approach, see for example Fig. 3 in Edlin et al. (2015)\cite{EHIborders}.

The approach we followed to set the cut-off score for handedness was based on the participants' individual answers in the EHI questionnaire. A person was considered as right-handed if they were able to execute all ten mentioned actions (without considering preferred foot nor eye) with the right hand (at least one \enquote{+} mark in the questionnaire's right-hand column for each activity). Based on the lowest EHI score of these right-handed participants, which was 40 (participant 7), the cut-off score was set in a way that $\geq40$ means right-handed. Correspondingly, $\leq-40$ was considered as left-handed, although the same type of analysis for the left hand would have led to a different result because of missing markers in the category writing, which we assumed to be due to historically relearned handedness from left- to right-hand writing. Nevertheless, participant 29 was considered (the only) left-handed (EHI $-70$). Participants 8, 20, and 22 were identified as ambidextrous.

 \section{Results}
This section on the results of our work is split into two parts. First, general observations and movement characteristics of the inspected transport trajectories will be presented. After that, the examination of the introduced measures for variability quantification will follow and be set in relation to separability by statistical analysis.

\subsection{General Observations}
General observations and notions that were made during analysis will be described in the following, concerning the velocity shapes, path linearity, timing, and planarity.

\subsubsection{Transport over Time}
As a first key point, it was observed that all measured trials presented the expected bell-shaped velocity curves in the direction of transport within three-dimensional space, which was evident in the Cartesian $y$ direction after the introduced rotation. This bell shape lays the ground for the subsequent symmetry examination in \cref{res_trajVarMeas} with mainly positive skewness for right-handed participants -- and negative values for the left-handed participant.

When inspecting the positional course of the transport component over time during the travel phase, a widely linear relation could be observed, which indicates constant transport. The median regression coefficient was $0.9949$ for the left hand and $0.9950$ for the right hand (medians of all trials per participant and target, followed by the median over participants and targets). Although no substantial differences between the targets could be found when comparing the coefficients of linear regression, the following minor pattern seems to turn out for both hands:
\begin{itemize}
    \item between the outermost ipsilateral and center target: slightly lower regression coefficients with higher variance,
    \item between the outermost contralateral and center target: slightly higher regression coefficients with lower variance, and
    \item outermost ipsilateral target: lowest variance.
\end{itemize}

\subsubsection{Path Shape in 2D Plane}
\begin{figure}[ht]
	\centering
	\includegraphics[width=0.8\linewidth]{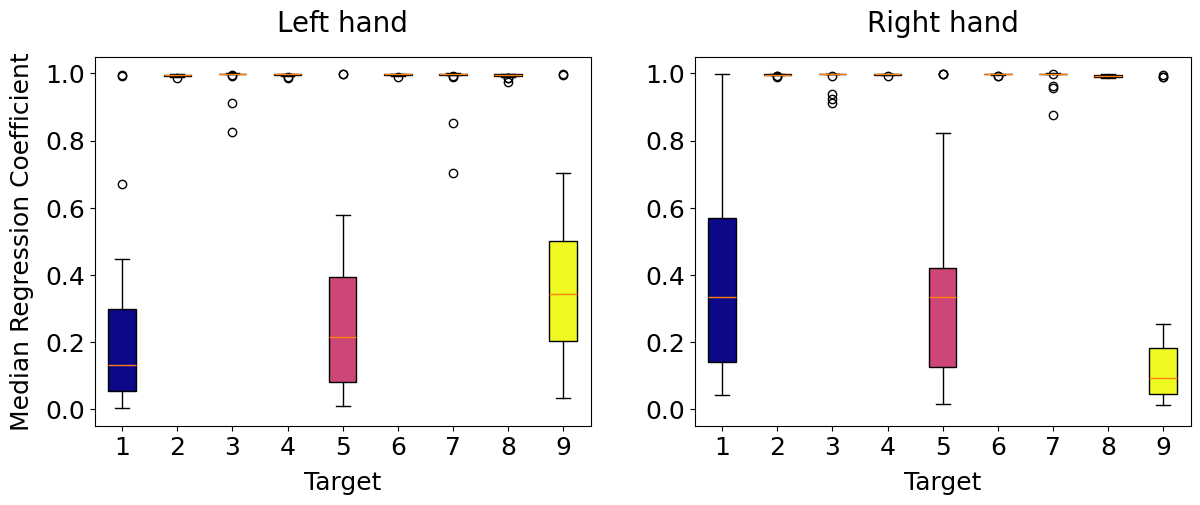}
	\caption{Distributions of all participants' medians of x-y-plane linear regression coefficients over targets, quantifying straightness of transport paths (left hand and right hand); only right-handed participants (EHI$\geq$40).}
	\label{fig:regressionXY}
\end{figure}

The shape of paths in the x-y-plane without considering time behavior was also examined. In particular, the original paths in the x-y-plane were expected to be as straight as shown in the literature for pure 2D movements. Thus, linear regression was applied to each trial's path in the x-y-plane and the median regression coefficients were calculated across participants for each target. The distribution of linear regression coefficients for all right-handed participants is visualized in \cref{fig:regressionXY}. Linear regression confirmed path straightness for all tasks except for the center and the outermost targets, for which the regression coefficients were fundamentally lower. When excluding these three targets, the median of median regression coefficients of all participants was calculated as 
0.9973 for the left hand and 
0.9977 for the right hand.

\begin{figure}[ht]
	\centering
	\includegraphics[width=\linewidth]{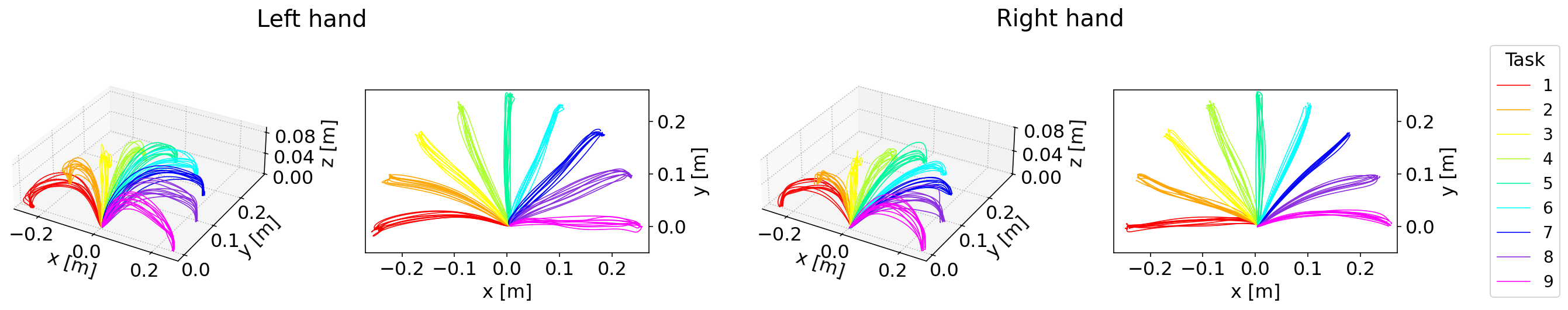}
    \caption{Movement paths before rotation of a representative participant (participant 25), in 3D and in the x-y-plane, both hands. Trial paths belonging to the same task target have the same color.}
	\label{fig:palm}
\end{figure}

\Cref{fig:palm} shows the recorded position curves of a representative participant. Specifically in the two-dimensional plots of the x-y-plane, a mirrored behavior between the left and the right hand became apparent. Further, it could be seen that some trials tended to escape the pattern of straight paths, here particularly visible for the outermost targets. Also, the second ipsilateral target seemed to expose this behavior; however, this did not appear as an overall pattern in the distribution of medians. While the outermost ipsilateral targets were characterized by escape-from-straight patterns towards positive y-direction, a more diverse escaping behavior for the outermost contralateral targets was observed.

\subsubsection{Trial Duration}
With regard to timing behavior, for both hands, there were no fundamental deviations between the travel phase durations of movements to differing targets for an individual. Without significance, there might be a slightly increasing duration from ipsi- to contralateral targets (with the outermost targets minorly infringing this pattern). 

When calculating the median of travel phase trial durations per participant and target, followed by averaging across participants and targets, this mean (and standard deviation) was \SI{0.231\pm0.074}{\second} for the left hand and \SI{0.231\pm0.081}{\second} for the right hand.

When looking at the duration of the overall movement instead of the travel phase alone, the described pattern was substantially stronger and higher standard deviations between targets were observable (left hand: \SI{0.540\pm0.140}{\second}, right hand: \SI{0.517\pm0.122}{\second}).

Considering a target distance of \SI{25}{\cm} for all tasks, the observations regarding trial duration could be an indication for local isochrony (in particular for the travel phase), rather than global isochrony across targets (due to higher variances in total duration).

\subsection{Movement Planarity}
\begin{figure}[ht]
	\centering
	\includegraphics[width=0.8\linewidth]{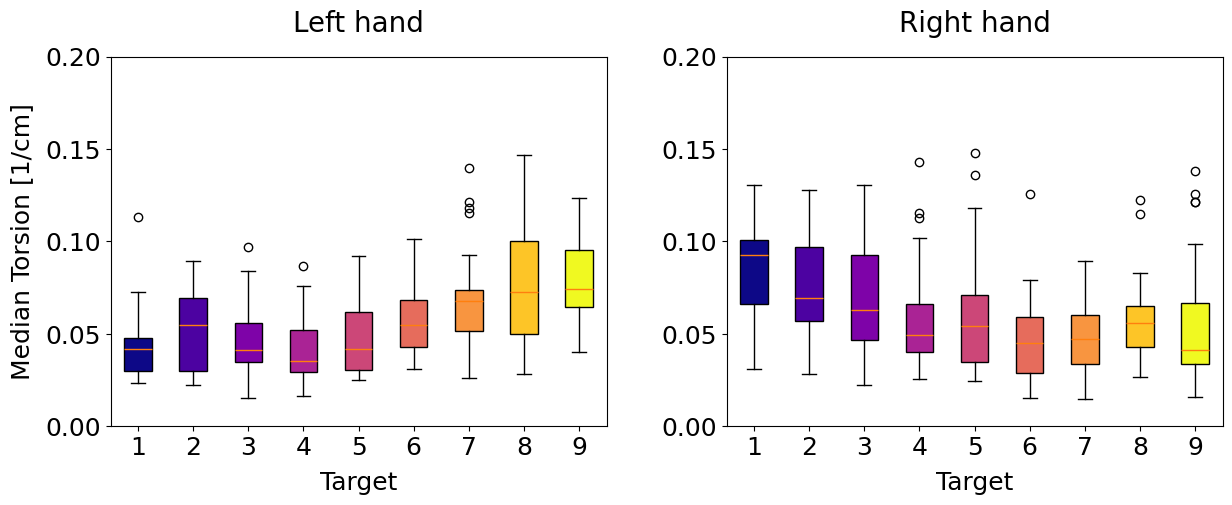}
	\caption{Distributions of all participants' torsion medians over targets. Trajectory torsions were first calculated for the travel phase of each trial and averaged by mean of trials. The left- and right-hand movement distributions of only right-handed participants (EHI$\geq$40) are depicted. A pattern from the left to the right targets is visible, which is mirrored between left and right-hand movements, and can be unified as a pattern from ipsi- to contralateral tasks.}
	\label{fig:allTorsions}
\end{figure}

The movement planarity has been analyzed using the definition of torsion given in \cref{ref:methods_torsion}. The data confirmed that torsions of the trajectories were minimal during the motion travel phase. When calculating all trials' medians per participant and target, followed by the median across participants and targets, \SI{0.05095}{\per\cm} for the left hand and \SI{0.05377}{\per\cm} for the right hand were obtained, attesting path planarity. \Cref{fig:allTorsions} visualizes the trajectory torsions per target by showing the distributions of all right-handed participants' torsion medians during the travel phase. It can be seen that, on average, there seems to be a typical pattern from ipsilateral to contralateral targets for both hands. The averaged torsion reaches the highest values for the outermost contralateral target, decreasing towards the center targets. For both sides, this is followed by a smaller increase with a local maximum at the second ipsilateral target.

 \subsection{Examination of Trajectory and Variability Measures} \label{res_trajVarMeas}
In this section, following the structure in \cref{methods_quantities}, the groups of static and dynamic measures are examined. Among the presented measures for variability, several turned out to represent the variance of movement to a fundamentally greater extent than others. Only those with the most promising separability between movement targets will be presented in detail in the following; see also \cref{discussion} and \cref{tab:ratios_single}. Furthermore, those quantities mentioned as alternative measures are not specifically discussed here, since they are supposed to represent the same characteristics as their counterparts (plane angle/x deflection, velocities/duration).

It will be shown in the following that the distributions of the finally selected variability criteria over the targets expose specific characteristic patterns. These are typically mirrored between the left and the right-hand side. For both hands, on average, a typical pattern from ipsilateral to contralateral targets is evident.

To illustrate those distribution patterns and to utilize them for later modelling purposes, polynomials were fit and added to the plots. For the angle, polynomials of degree 4 were appropriate, while a degree of 3 was considered sufficient for the amplitude, skewness, and velocity properties. When choosing the degree, it was selected at the point where further increases did not substantially reduce the fit residuals anymore. 

\subsubsection{Static Properties}
\begin{figure}[H]
	\centering
	\includegraphics[width=\linewidth]{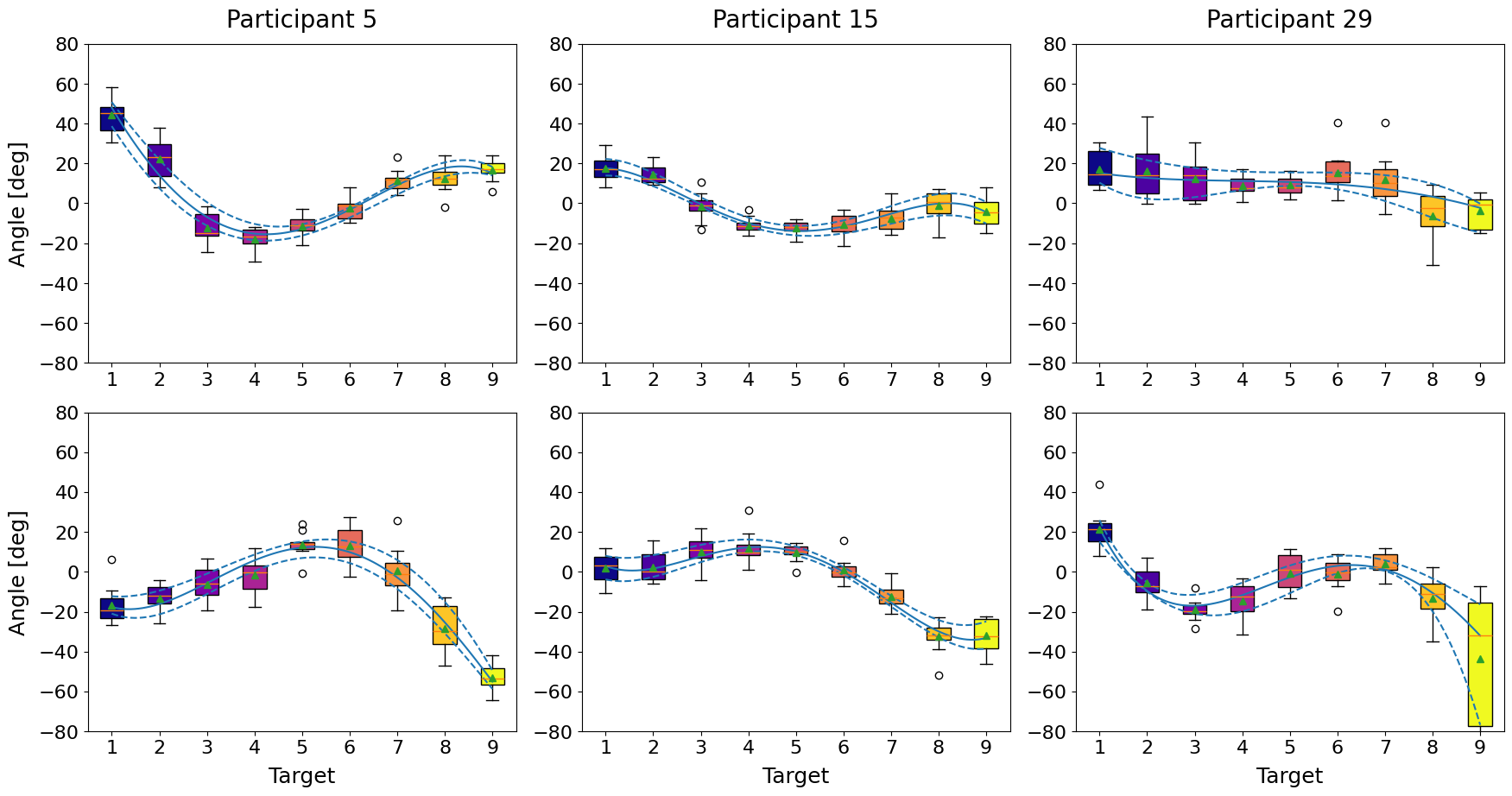}
	\caption{Typical distribution of fitted plane angles over all trials per target (participants 5, 15 [right-handed], 29 [left-handed]). In addition, the 4th-degree polynomial fits of the quartiles are plotted over the bar chart. Top: left hand, bottom: right hand.} \label{fig:boxplotAnglePoly4}
\end{figure}

In the depictions of the angles (\cref{fig:boxplotAnglePoly4}) in the case of left-handedness, despite only one participant (29) belonging to the left-handed category (EHI$\leq$-40), it is observable that their left-hand pattern is mainly mirrored at the right outer targets (targets 7--9) in comparison to the right-handed group. In contrast, the right-hand pattern of the left-hand participant is mainly mirrored at the left outer targets (targets 1--3) compared to the right-handed group. This can be summarized as a laterality-mirroring at the contralateral targets.

\begin{figure}[H]
	\centering
	\includegraphics[width=\linewidth]{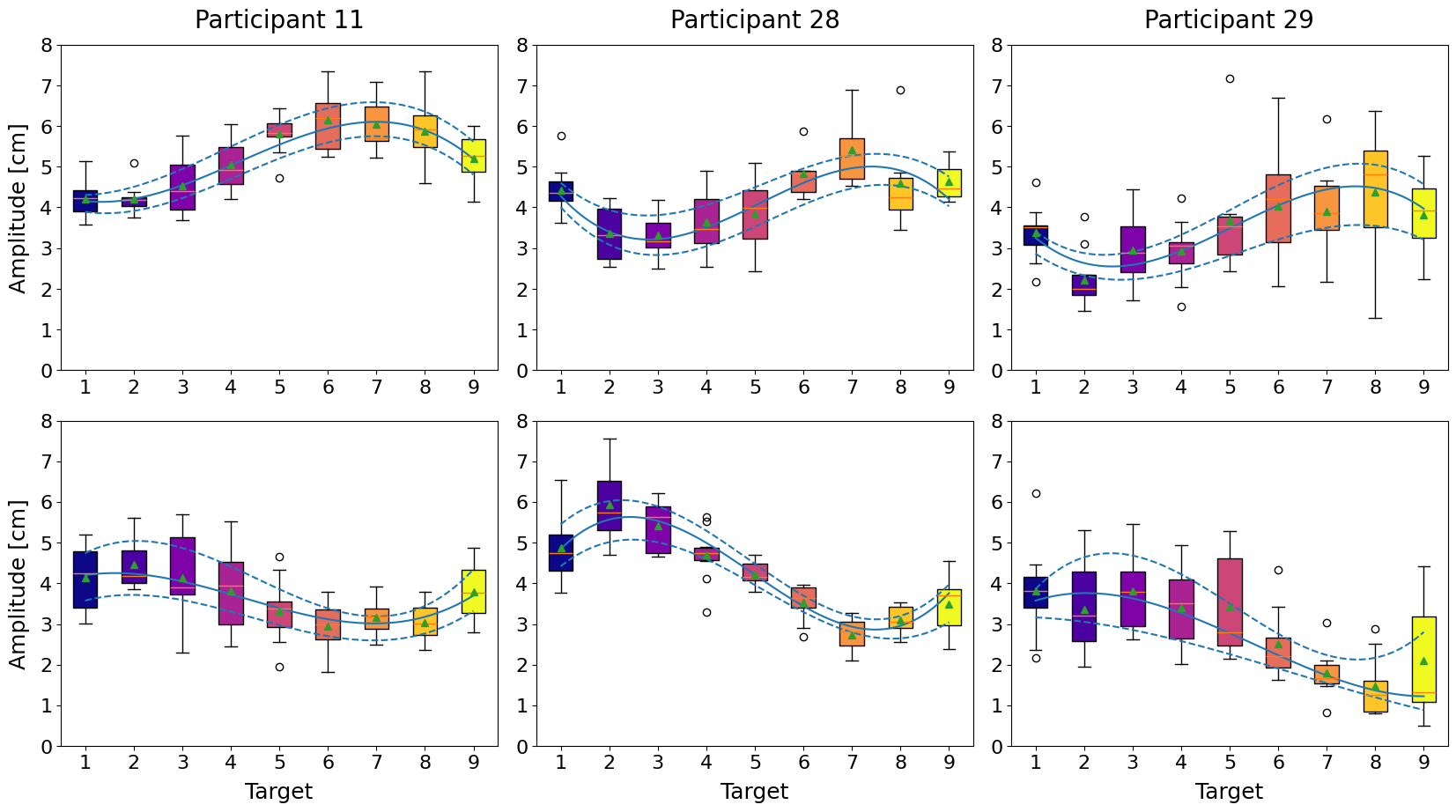}
	\caption{Typical distribution of amplitudes over all trials per target (participants 11, 28 [right-handed], 29 [left-handed]). In addition, the 3rd-degree polynomial fits of the quartiles are plotted over the bar chart. Top: left hand, bottom: right hand.} \label{fig:boxplotAmplPoly3}
\end{figure}

\begin{figure}[H]
	\centering
    \includegraphics[width=0.9\linewidth]{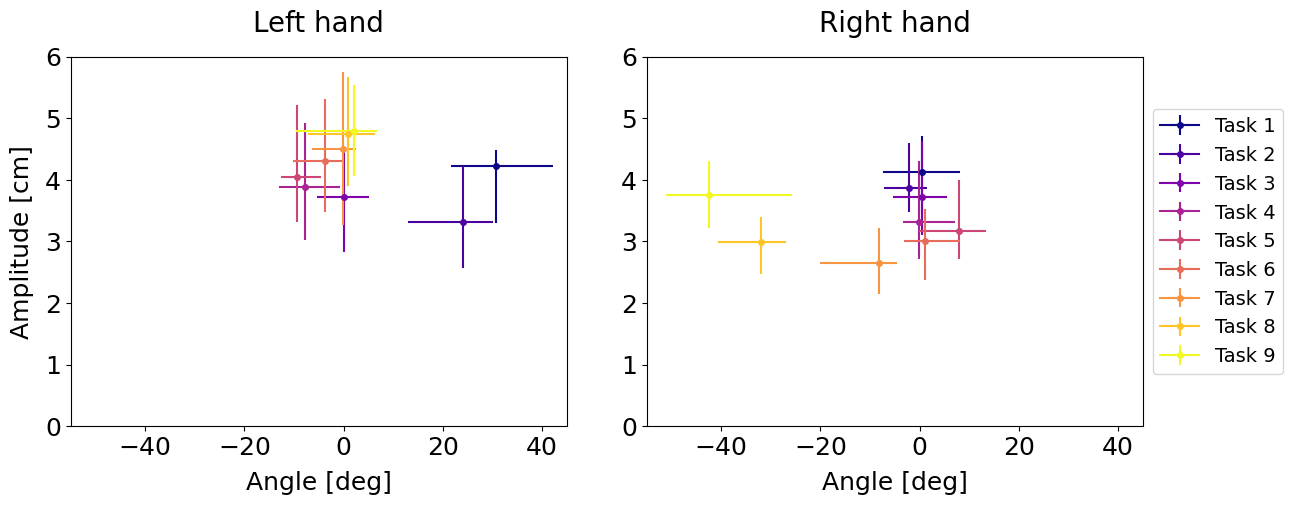}
	\caption{Static properties: Quartiles of all participants' medians of fitted plane angles and amplitudes per task (left hand and right hand); only right-handed participants (EHI$\geq$40).} \label{fig:allAmplAngle}
\end{figure}

The combined patterns of the static properties angle and amplitude (as a visualization of the positional domain) are shown in \cref{fig:allAmplAngle} for both the left-hand and the right-hand side. In this illustration, only the right-handed participants were taken into account. Furthermore, the variances of single participants' target-specific distributions are not considered there. It shows the medians of medians, and the bars mark the 25\% and 75\% percentiles of the median distribution.

When analyzing these plots, a mirrored behavior between the left-hand and the right-hand paths can be assessed. Without regard to significance, the following observations can be made on average: The two outermost contralateral targets single out from the others, specifically regarding angle. For the left hand, from those contralateral targets, target 9 exposes a higher amplitude and a greater angle than target 8. The same behavior is the case for targets 1 and 2 when looking at the right hand. The remaining targets seem to broadly constitute one cluster around 0° plane angle. However, the ipsilateral targets (6--9 for the left hand, 1--4 for the right hand) also expose a minor pattern. Especially, for the left hand, those targets show a continuous reduction of amplitude and angle when getting towards the straight center target 5. With small deviations (particularly for the outermost target), the mirrored behavior (increase of angle with decrease of amplitude) can instead be seen for the right hand.

On average, the straight center target exposes the maximum negative angle for the left hand and the maximum positive angle for the right hand. After that, there is a turn in the course of angle from target 5 to 4 on the left side and target 5 to 6 on the right side, while the amplitude still decreases. For the left-hand target 3, and for the right-hand target 7, the previously described course is continued, while target 7 on the right side stands further out with regard to angle.

Generally speaking, the movements of the left hand led to higher amplitudes than their right-hand counterparts for the right-handed participants.

\subsubsection{Dynamics Properties}

For the velocity features, the travel phase end velocity turned out to be inappropriate (\cref{tab:ratios_single}). For the travel phase start velocity and maximum velocity, the strongest effect was visible when calculating them with regard to the transport component of the velocity. The lift/descend component of velocity did not contribute substantially to separability. In contrast, when considering the total velocity, the effect of transport velocity was diminished by lift/descend velocity.

\begin{figure}[H]
	\centering
	\includegraphics[width=\linewidth]{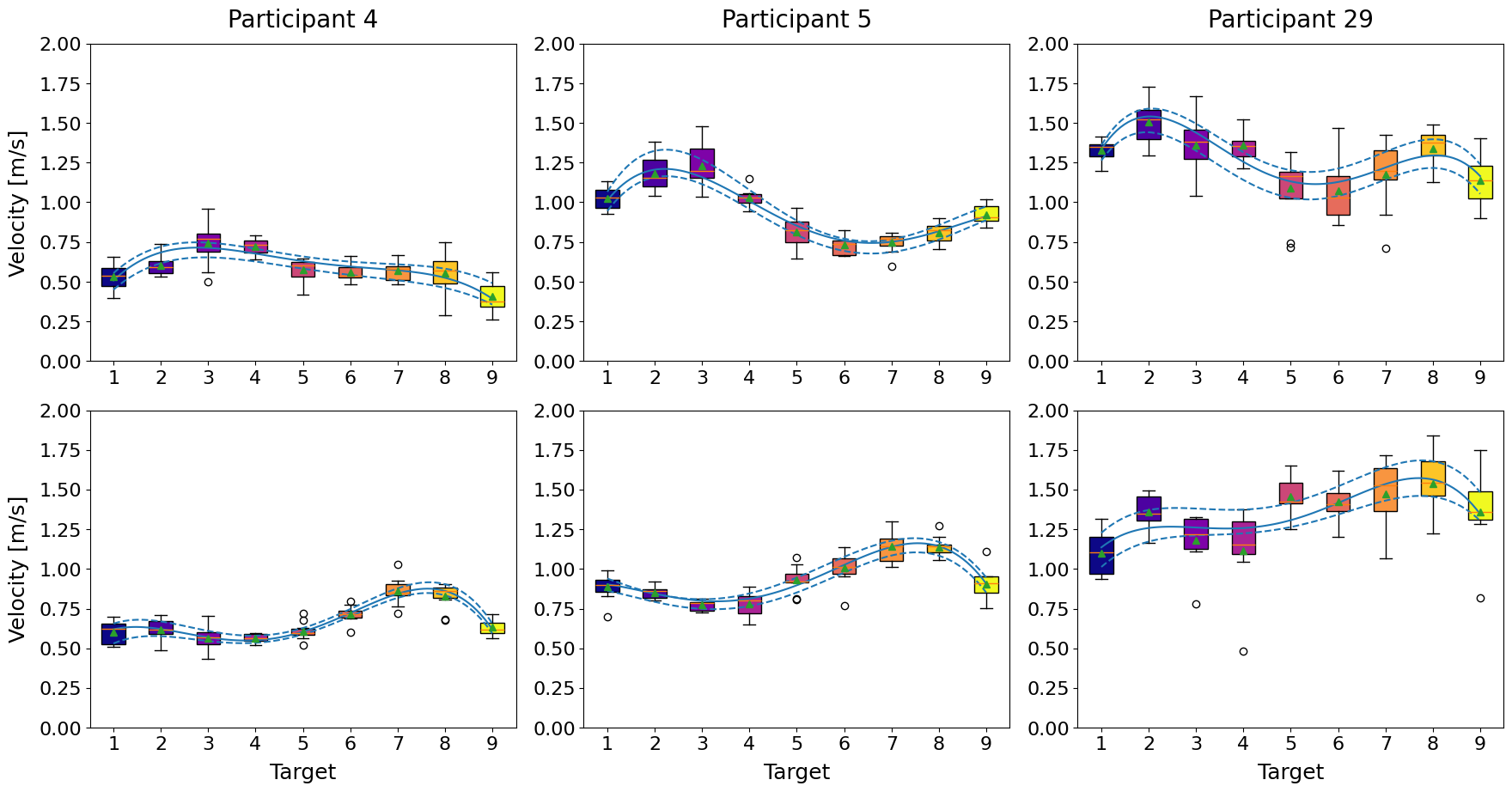}
	\caption{Typical distribution of travel phase start velocity over all trials per target (participants 4, 5 [right-handed], 29 [left-handed]). In addition, the 3rd-degree polynomial fits of the quartiles are plotted over the bar chart. Top: left hand, bottom: right hand.} \label{fig:boxplotVelStartPoly}
\end{figure}

\begin{figure}[H]
	\centering
	\includegraphics[width=\linewidth]{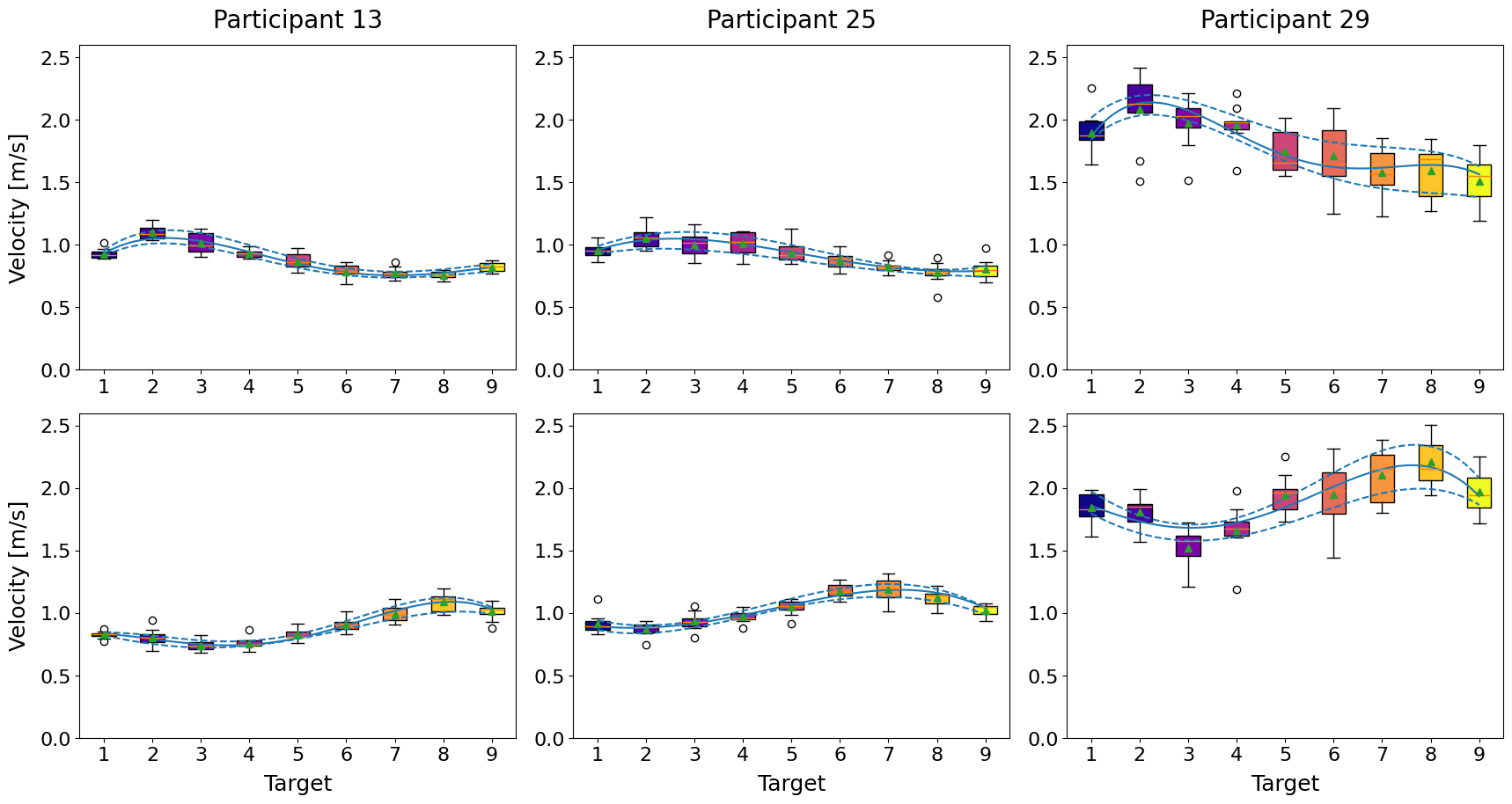}
	\caption{Typical distribution of maximum velocity over all trials per target (participants 13, 25 [right-handed], 29 [left-handed]). In addition, the 3rd-degree polynomial fits of the quartiles are plotted over the bar chart. Top: left hand, bottom: right hand.} \label{fig:boxplotVelMaxPoly}
\end{figure}

The illustrations of the travel phase start velocity in \cref{fig:boxplotVelStartPoly} as well as the maximum velocities in \cref{fig:boxplotVelMaxPoly} with polynomial fits expose a double-peak structure over the targets. For the right-handed participants, the global maximum can be found at ipsilateral targets (around 7--8 for the right hand; around 2--3 for the left hand), followed by a decrease towards the other side. A local maximum is located at the contralateral side, but -- in comparison -- shifted further towards the outermost target. This means the local maximum is around target 8 for the left hand, but sometimes even at target 9. For the right hand, vice versa, this local maximum is at around targets 1--2. 

For velocity, the patterns do not seem to be mirrored for the left-handed participant. Instead, the movements of participant 29 expose a similar structure regarding travel phase start and maximum velocity. In general, the maximum velocity tends to show a lower overall variance between trials than the travel phase start velocity.

\begin{figure}[H]
	\centering
    \includegraphics[width=0.7\linewidth]{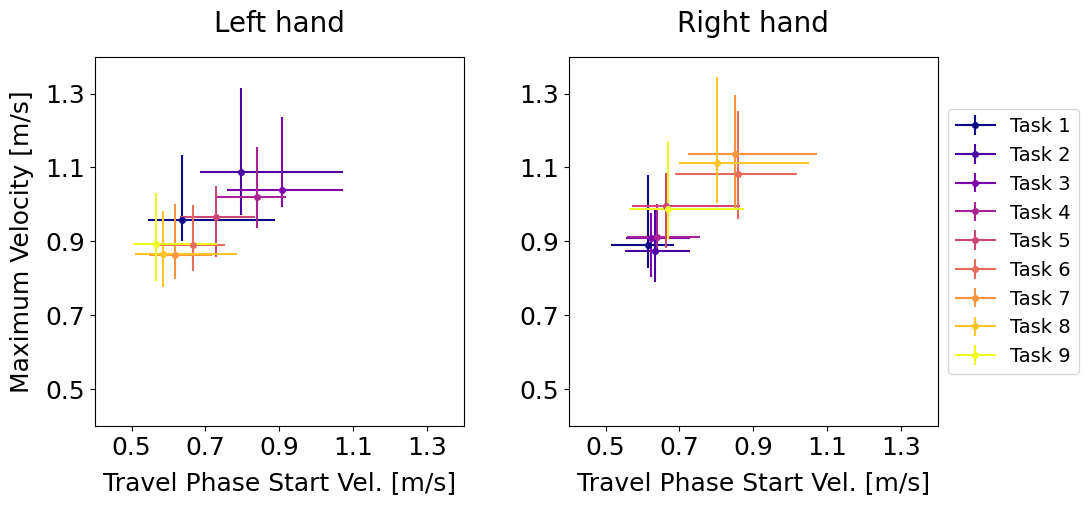}
	\caption{Quartiles of all participants' medians of travel phase start velocities and maximum velocities (left hand and right hand); only right-handed participants (EHI$\geq$40)} \label{fig:allMaxVelStartVel}
\end{figure}

The combination of start and maximum velocity in \cref{fig:allMaxVelStartVel} illustrates this relationship, as both quantities seem to correlate to some extent. However, for the case of the outermost ipsilateral target (target 1 for the left hand and target 9 for the right hand), it can be seen that its start and maximum velocities interestingly range close to those of the center target 5, as opposed to the overall pattern.

\begin{figure}[H]
	\centering
    \includegraphics[width=0.9\linewidth]{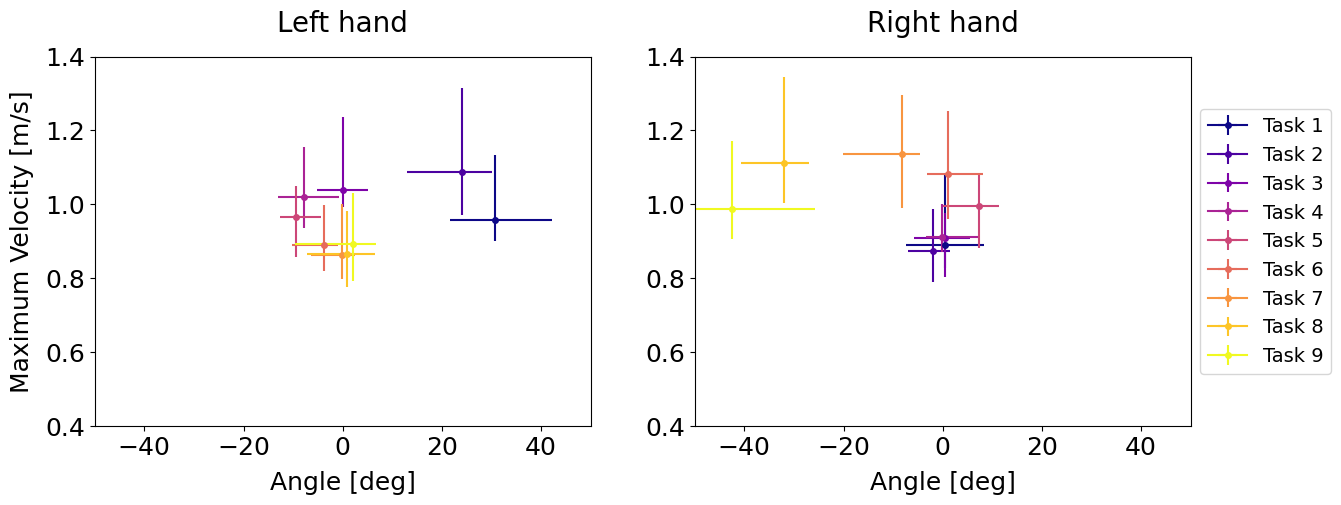}
	\caption{Quartiles of all participants' medians of fitted plane angles and maximum velocities (left hand and right hand); only right-handed participants (EHI$\geq$40)} \label{fig:allMaxVelAngle}
\end{figure}

\Cref{fig:allMaxVelAngle} shows the maximum velocity over the fitted angle and combines the particular findings to merge the most effective static and dynamic measures. A circular structure can be seen, which is tighter for the contralateral side and opens up towards the ipsilateral targets. As expected, this course is mirrored with regard to laterality.

The overall skew distribution of all right-handed participants' medians showed that the values were positive in most cases for both hands. The median of medians of all single trials from all right-handed participants was 0.086 for the left hand and 0.090 for the right hand, respectively. This means that on average, the velocity bell curves were leaning towards the start and not towards the target (with a few exceptions, especially for some intermediate contralateral trials). Thus, the velocity increased faster than it decreased.

\begin{figure}[H]
	\centering
	\includegraphics[width=\linewidth]{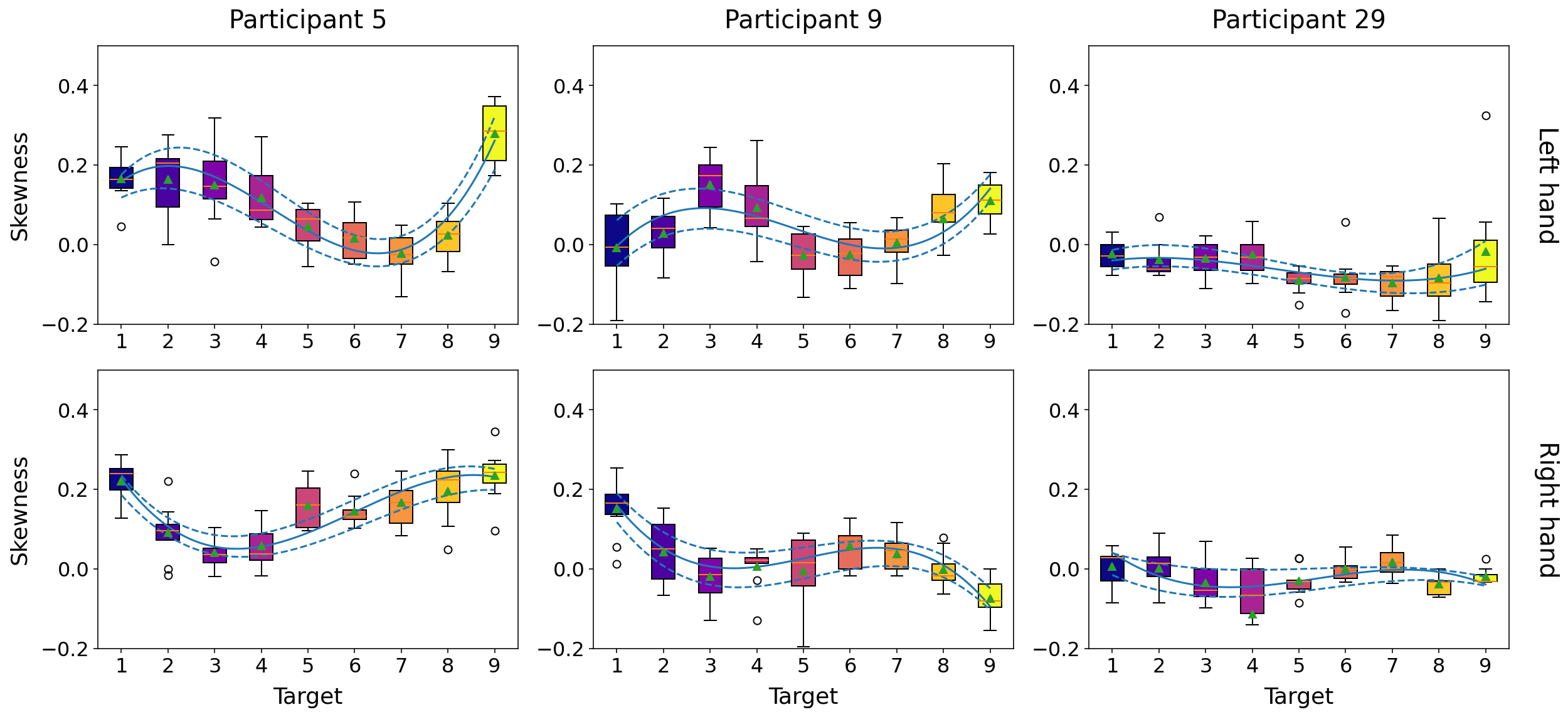} \caption{Typical distribution of velocity skewness over all trials per target (participants 5, 9 [right-handed], 29 [left-handed]) with 3rd-degree polynomial fits of the quartiles. Top: left hand, bottom: right hand.} \label{fig:boxplotSkewPoly}
\end{figure}

As observable in \cref{fig:boxplotSkewPoly}, this tendency was most prominent for the outermost contralateral targets and between the center and the ipsilateral targets. The minimum skewness is observable between the center and the contralateral targets.

Interestingly, the left-handed participant mainly showed negative skewness values for both hands. This means a slower initial increase of velocity than a final decrease.

 \subsection{Stochastic Analysis}
For the introduced variability measures, statistical analyses were conducted as described in \cref{methods}.

\subsubsection{Homoscedasticity}\label{Levene}

\begin{figure}[h]
	\centering
    \includegraphics[width=\linewidth]{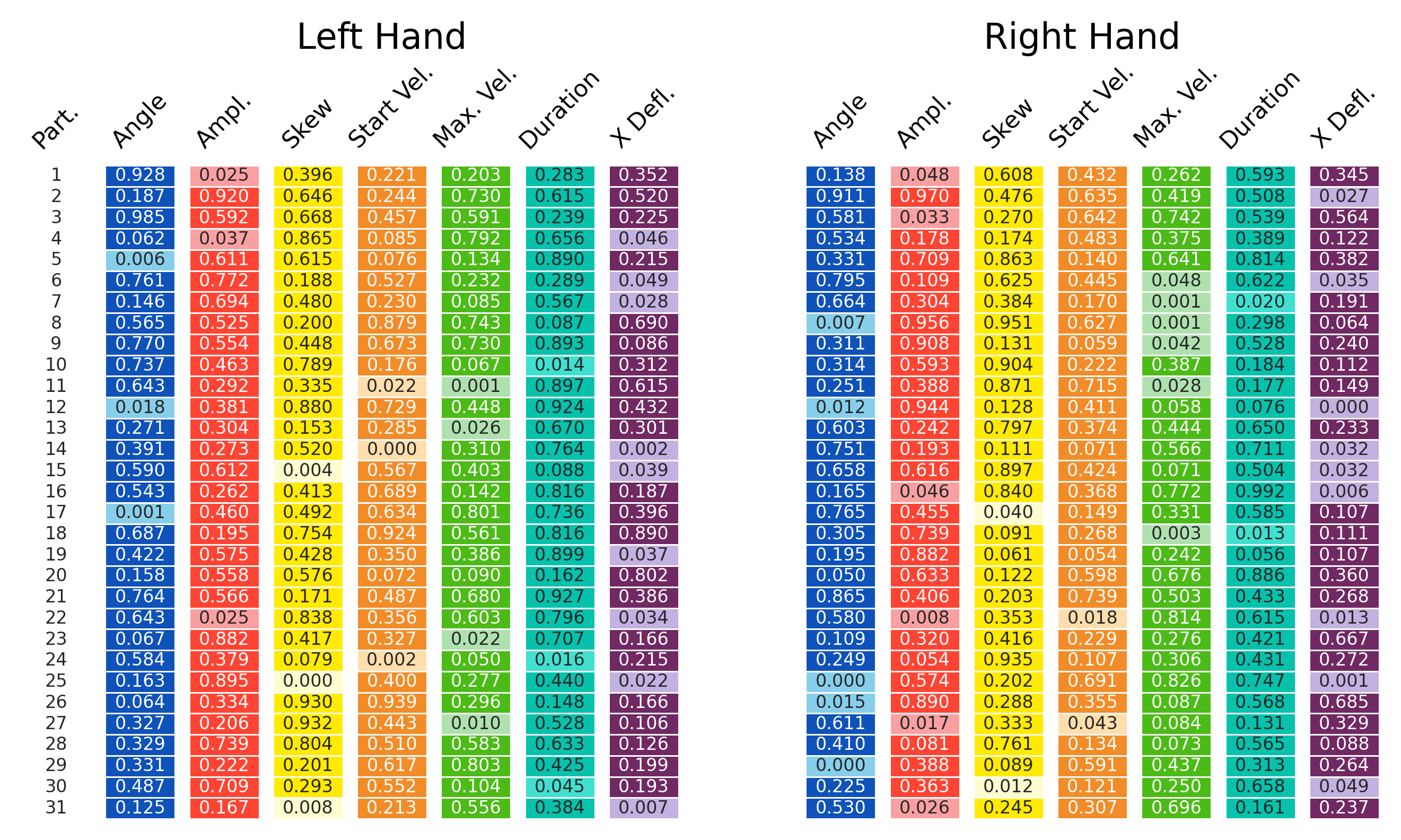}
	\caption{Compilation of the results of Levene's test (left hand and right hand); the resulting p-values are shown for every single participant for the variability measures angle, amplitude, the symmetry measures, travel phase start velocity and maximum velocity, as well as for the alternative measures (deflection in x-direction and duration). If the test did not show any significant difference ($p \leq 0.05$) between the variances of the tasks, the respective box is filled with a light color; otherwise, it is dark.}
	\label{fig:levene}
\end{figure}

The comparison of variances between the targets of an individual by means of Levene's test showed that for most participants homoscedasticity could be assessed at a significance level of $\alpha=0.05$, indicating homogeneity of variances between the groups of movements to differing targets. It can be seen in \cref{fig:levene} that different trajectory measures led to slightly differing results of homoscedasticity between the task groups. For each measure, particular heteroscedastic participants stand out, from which no pattern was noticeable between hands or across different measures. While for most measures, this only concerns a small number of participants, the x deflection showed nine exceptional participants for each hand ($\sim 29\%$).

\subsubsection{ANOVA and Simple Main Effects}
Presuming normality by visual inspection of the quantile-quantile plots of residuals and homoscedasticity within each group (disregarding few exceptions with heteroscedasticity, see \cref{Levene}), a two-way ANOVA with the two factors participant and task was conducted for each quantity; see \cref{tab:anova} for the results.

\begin{table}[H]
	\centering
	\caption{Two-way ANOVA results for all introduced measures (factors participant, task, and interaction of participant and task)} \label{tab:anova}
\scalebox{0.9}{\begin{tabular}{@{}ll|rlccc|rlccc@{}}
		\toprule
		& &          \multicolumn{5}{|c|}{Left hand}   & \multicolumn{5}{c}{Right hand}   \\ \midrule
		& &                &       & p         & $\eta_p^2$ & $\omega_p^2$ &  &  & p & $\eta_p^2$  & $\omega_p^2$ \\ \midrule
		Angle & Part. & $F(30, 2340)$ & $= 16.37$ & $< 0.001$ & 0.173      & 0.150    & $F(30, 2389)$ & $= 26.15$ & $< 0.001$ & 0.247  & 0.220 \\
		& Task        & $F(8, 2340)$ & $= 498.71$ & $< 0.001$ & 0.630      & 0.603    & $F(8, 2389)$ & $= 529.39$ & $< 0.001$ & 0.639  & 0.613 \\
		& Inter. & $F(240, 2340)$ & $= 8.62$ & $< 0.001$ & 0.469   & 0.411        & $F(240, 2389)$ & $= 7.63$ & $< 0.001$ & 0.434      & 0.374     \\ \midrule
		
		Amplitude & Part. & $F(30, 2340)$ & $= 121.82$ & $< 0.001$ & 0.610 & 0.581    & $F(30, 2389)$ & $= 117.54$ & $< 0.001$ & 0.596  & 0.567 \\
		& Task        & $F(8, 2340)$ & $= 73.17$ & $< 0.001$ & 0.200    & 0.181    & $F(8, 2389)$ & $= 120.76$ & $< 0.001$ & 0.288  & 0.264 \\
		& Inter. & $F(240, 2340)$ & $= 2.30$ & $< 0.001$ & 0.191   & 0.106    & $F(240, 2389)$ & $= 3.14$ & $< 0.001$ & 0.240      & 0.162     \\ \midrule
		
		Skewness & Part. & $F(30, 2340)$ & $= 31.73$ & $< 0.001$ & 0.289   & 0.260    & $F(30, 2389)$ & $= 42.65$ & $< 0.001$ & 0.349  & 0.319 \\
		& Task        & $F(8, 2340)$ & $= 31.02$ & $< 0.001$ & 0.096    & 0.084    & $F(8, 2389)$ & $= 54.94$ & $< 0.001$ & 0.155  & 0.139 \\
		& Inter. & $F(240, 2340)$ & $= 4.00$ & $< 0.001$ & 0.291   & 0.216    & $F(240, 2389)$ & $= 4.69$ & $< 0.001$ & 0.320  & 0.249     \\ \midrule
		
		TP Start Vel. & Part. & $F(30, 2340)$ & $= 275.12$ & $< 0.001$ & 0.779      & 0.758    & $F(30, 2389)$ & $= 249.37$ & $< 0.001$ & 0.758  & 0.736 \\
		& Task        & $F(8, 2340)$ & $= 261.85$ & $< 0.001$ & 0.472      & 0.443    & $F(8, 2389)$ & $= 185.48$ & $< 0.001$ & 0.383  & 0.356 \\
		& Inter. & $F(240, 2340)$ & $= 4.89$ & $< 0.001$ & 0.334   & 0.263        & $F(240, 2389)$ & $= 4.177$ & $< 0.001$ & 0.296      & 0.222     \\ \midrule
		
		Max. Vel. & Part. & $F(30, 2340)$ & $= 504.15$ & $< 0.001$ & 0.866   & 0.852    & $F(30, 2389)$ & $= 545.84$ & $< 0.001$ & 0.873  & 0.860    \\
		& Task        & $F(8, 2340)$ & $= 336.39$ & $< 0.001$ & 0.535      & 0.506    & $F(8, 2389)$ & $= 325.78$ & $< 0.001$ & 0.522     & 0.493    \\
		& Inter. & $F(240, 2340)$ & $= 4.20$ & $< 0.001$ & 0.301      & 0.227    & $F(240, 2389)$ & $= 3.45$ & $< 0.001$ & 0.257      & 0.180    \\ \bottomrule
	\end{tabular}
    }\end{table}

For all measures, the two-way ANOVA showed a statistically significant interaction between the effects of participant and task. Furthermore, the results indicate statistically significant main effects of participant and task.

The partial effect sizes describe medium to large effects for all measures. The largest overall effects have been found for maximum velocity as well as start velocity for the factor participant ($\omega^2>0.73$), followed by the factor task ($\omega^2>0.35$), and their interaction ($\omega^2>0.22$). The same order, though on a lower level, holds for amplitude: strongest effect for participant: $\omega^2>0.56$, medium effects for task and interaction ($\omega^2>0.18$, $\omega^2>0.10$). For skewness, the order of interaction ($\omega^2>0.21$) and task ($\omega^2>0.08$) is changed (participant: $\omega^2>0.26$). With large effects for task ($\omega^2>0.60$) as well as interaction ($\omega^2>0.37$) and a medium effect for participant ($\omega^2>0.15$), the fitted plane angle exposed a differing order of effects.

To explore differences between the single levels of both factors, i.\,e. between the targets for all participants and between the participants for all tasks, this was followed by ANOVA simple main effects analyses. The results on a per-participant basis are noted in the appendix.

In most cases, there was a statistically significant difference regarding the means of the particular measure between at least two groups ($p<0.05$). For the fitted plane angle, all cases of the simple main effects of participant as well as of task showed statistical significance ($p<0.001$). For the remaining measures, the simple main effects of participant were also significant ($p<0.001$), while the simple main effects of task showed few deviations.

\subsubsection{Post-hoc Analysis}
\begin{figure}[H]
	\centering
	\includegraphics[width=\linewidth]{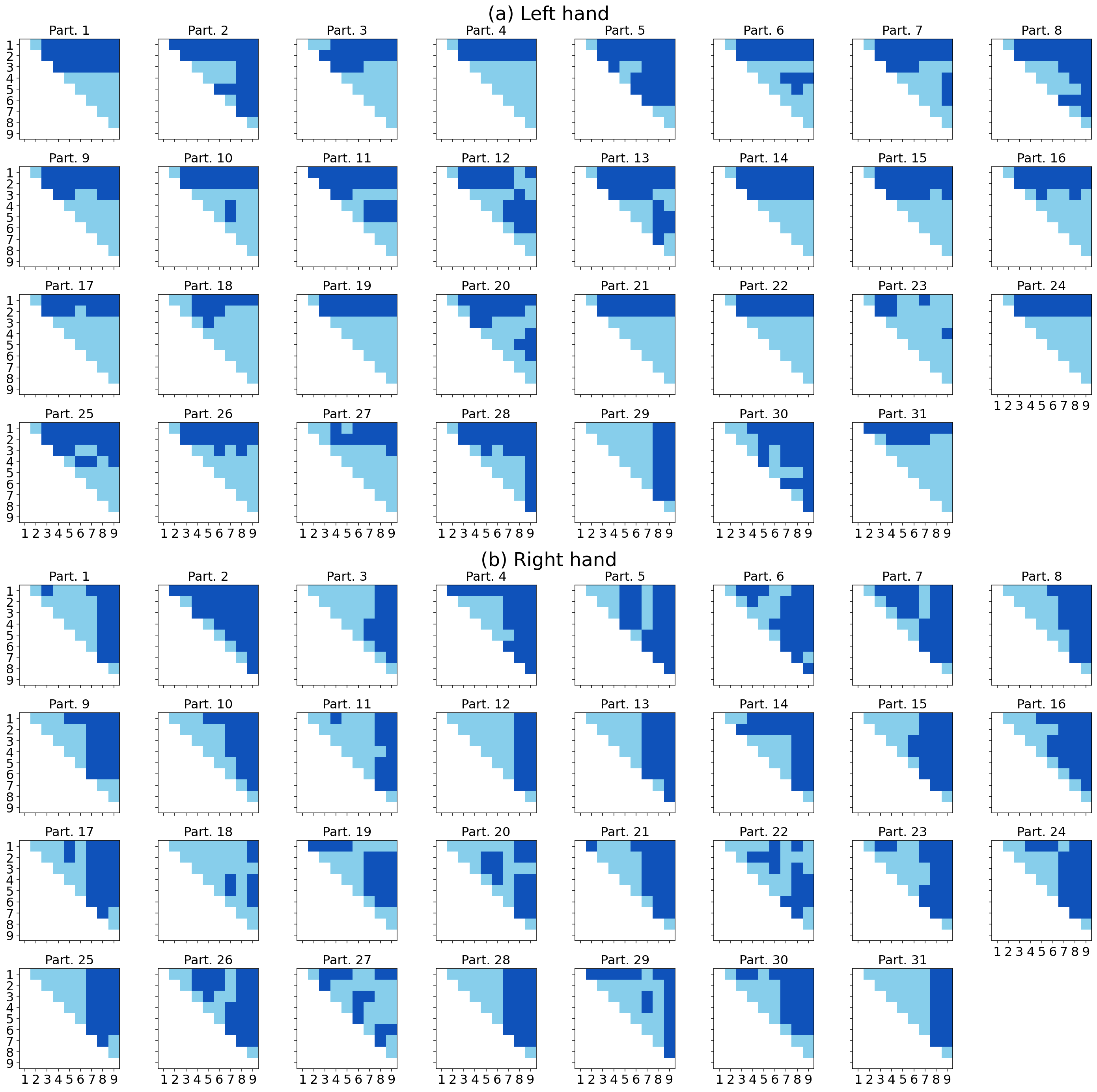}
	\caption{Post-hoc pairwise comparisons: Significant differences between tasks for all participants: fitted plane angle. Top: left hand. Bottom: right hand. Dark colors illustrate significant differences between the means of the respective task numbers ($p<0.05$), while light colors indicate that there was no significance in the test.}
	\label{fig:pairwisePart_angle}
\end{figure}

\begin{figure}[H]
	\centering
	\includegraphics[width=\linewidth]{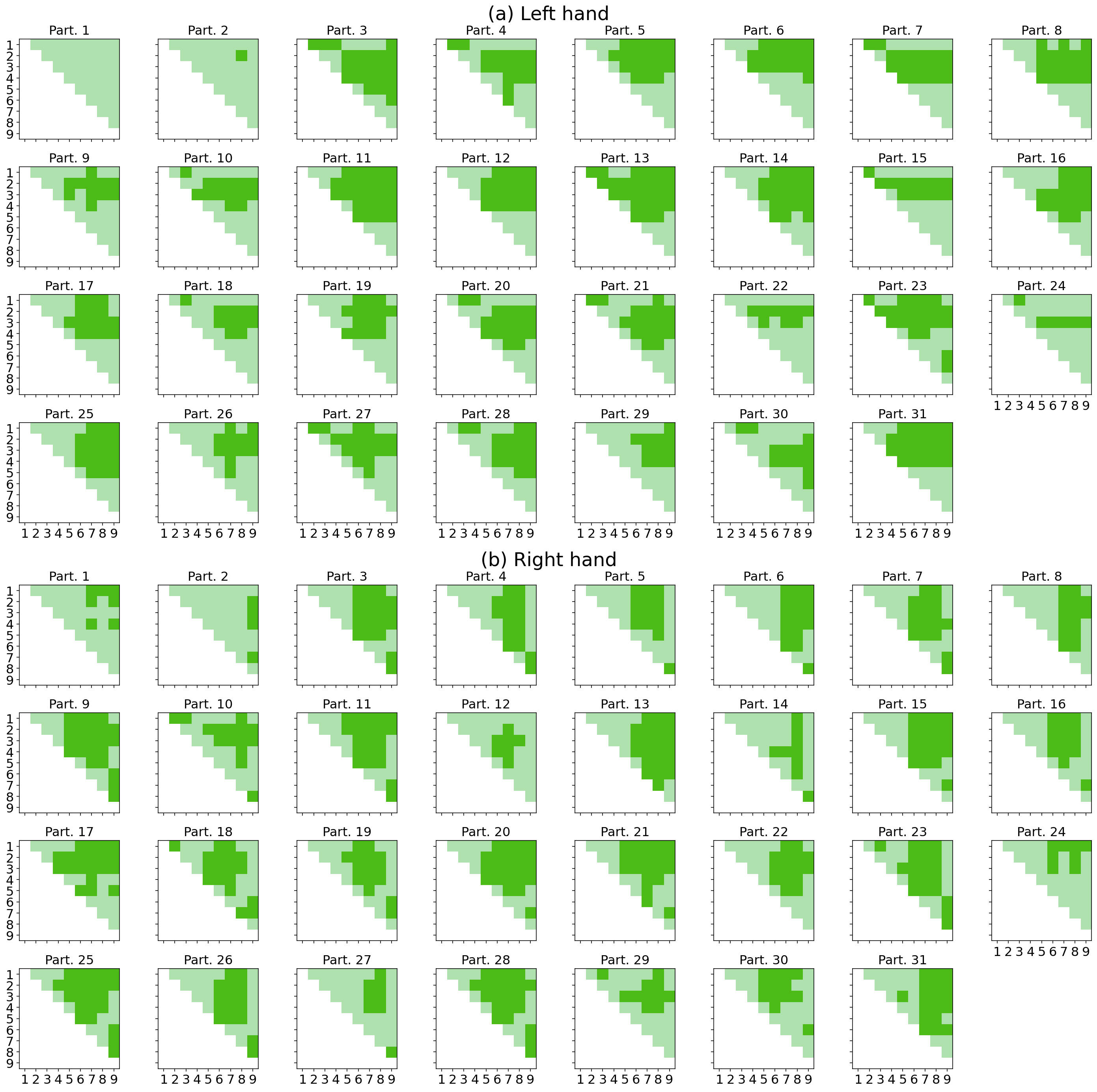}
	\caption{Post-hoc pairwise comparisons: Significant differences between tasks for all participants: maximum velocity, transport component. Top: left hand. Bottom: right hand. Dark colors illustrate significant differences between the means of the respective task numbers ($p<0.05$), while light colors indicate that there was no significance in the test.}
	\label{fig:pairwisePart_velMax}
\end{figure}

\begin{figure}[H]
	\centering
	\includegraphics[width=\linewidth]{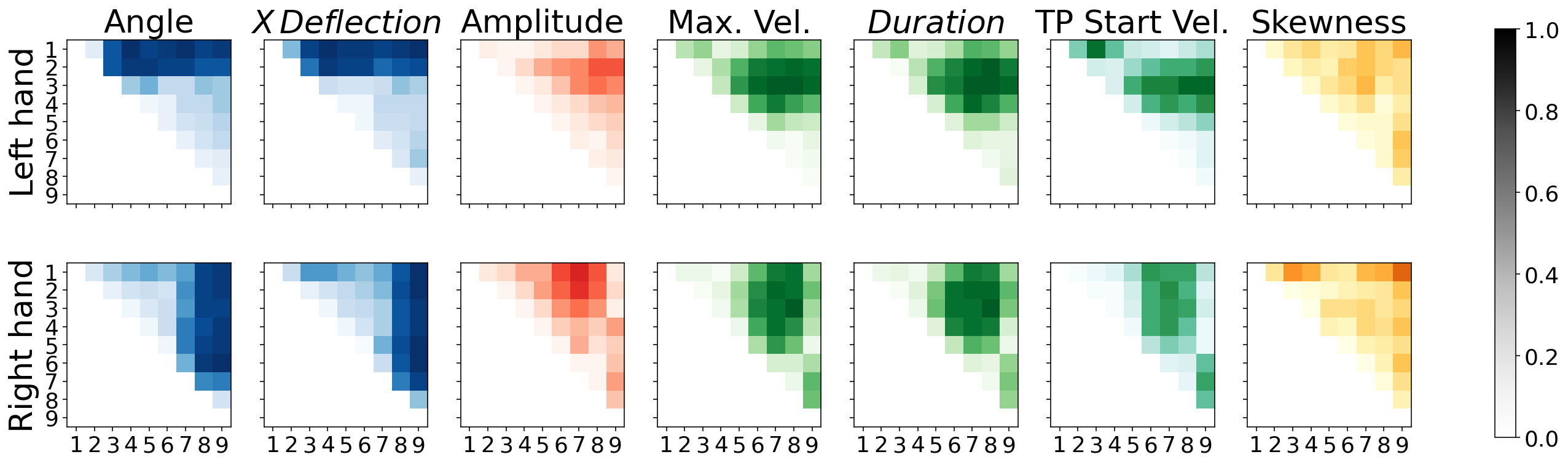}
	\caption{Average of post-hoc pairwise comparisons: For each measure, the mean of the binary significance results ($p<0.05$) of all right-handed participants (EHI$\geq$40) was calculated to reveal insights into inherent structures. The darker the color, the higher the proportion of persons with significant differences between the particular targets. Alternative measures are shown in the same color as their counterparts. Top: left hand. Bottom: right hand.}
	\label{fig:pairwisePartAVGsingle}
\end{figure}

With assumptions of normality and homoscedasticity, the results regarding significant differences between targets were further explored by Tukey HSD tests for pairwise comparisons. Based on 36 possible pairwise comparisons per participant and hand given the task setting, the results of these tests per participant are exemplarily depicted in \cref{fig:pairwisePart_angle} for the fitted plane angle and \cref{fig:pairwisePart_velMax} for the maximum velocity. For an overview, the averaged results (mean of binary significance results) over all right-handed participants are visualized in \cref{fig:pairwisePartAVGsingle}. These averaged numbers can be expressed as ratios of differentiation significance for a measure, referred to as separability ratios (see \cref{tab:ratios_single,tab:ratios_comb} for the results).

Besides the measures presented in the main effects analyses, we also looked into measures which we assume to represent similar characteristics, as introductorily mentioned in \cref{methods_quantities}. This comprises the deflection in x-direction (at maximum velocity) for the fitted plane angle, as well as a duration measure for maximum velocity.

When choosing a single measure, the highest statistically significant differentiability between different tasks could be observed for the angles of the fitted planes. Combining this property with amplitude, skewness, travel phase start velocity, or maximum velocity could reach a higher number of target pairs that were statistically significantly distinguishable, since the significant differences vary among the trajectory measures.

From the averaged plot, it can be seen that for the angle (and the x deflection), the highest significant differentiability is observed between the ipsilateral and the remaining targets. The velocity properties (and duration) show a pattern for the more central targets (compared to the remaining ones), although still focusing on the ipsilateral side. The amplitude seems to represent a subset of this structure. Nevertheless, the skewness reveals an interesting pattern -- although only marginally --  on the contralateral side. There is a slight accumulation of significant differences between the outer contralateral targets and the remaining ones.

Participant 2 showed the highest number of significant differences in angles, even without combining it with any other property. There was no additional effect of amplitude or skewness. But, for example, for the right hand in case of participants 5 and 28, a similar number could be achieved when combining angle and amplitude or skewness. On the contrary, for several participants, there was no significant difference in the pairwise comparison of amplitude or skewness at all. For the right hand of participant 18, even the angle differences were only significant in three cases.

The highest separability for a combination of two main measures could be achieved when merging the (static) angle with a (dynamic) velocity property, particularly the maximum velocity, namely averaged 69.8\%.For comparison, similar results could be found by trend for the combination of angle and travel phase start velocity, although it was observable that the maximum velocity was able to provide additional information in several cases, improving the overall performance. The combination of the alternative static and dynamic measures (x deflection and duration) could even slightly increase the separability, up to an average of 72.6\%.

\begin{figure}
	\centering
	\includegraphics[width=\linewidth]{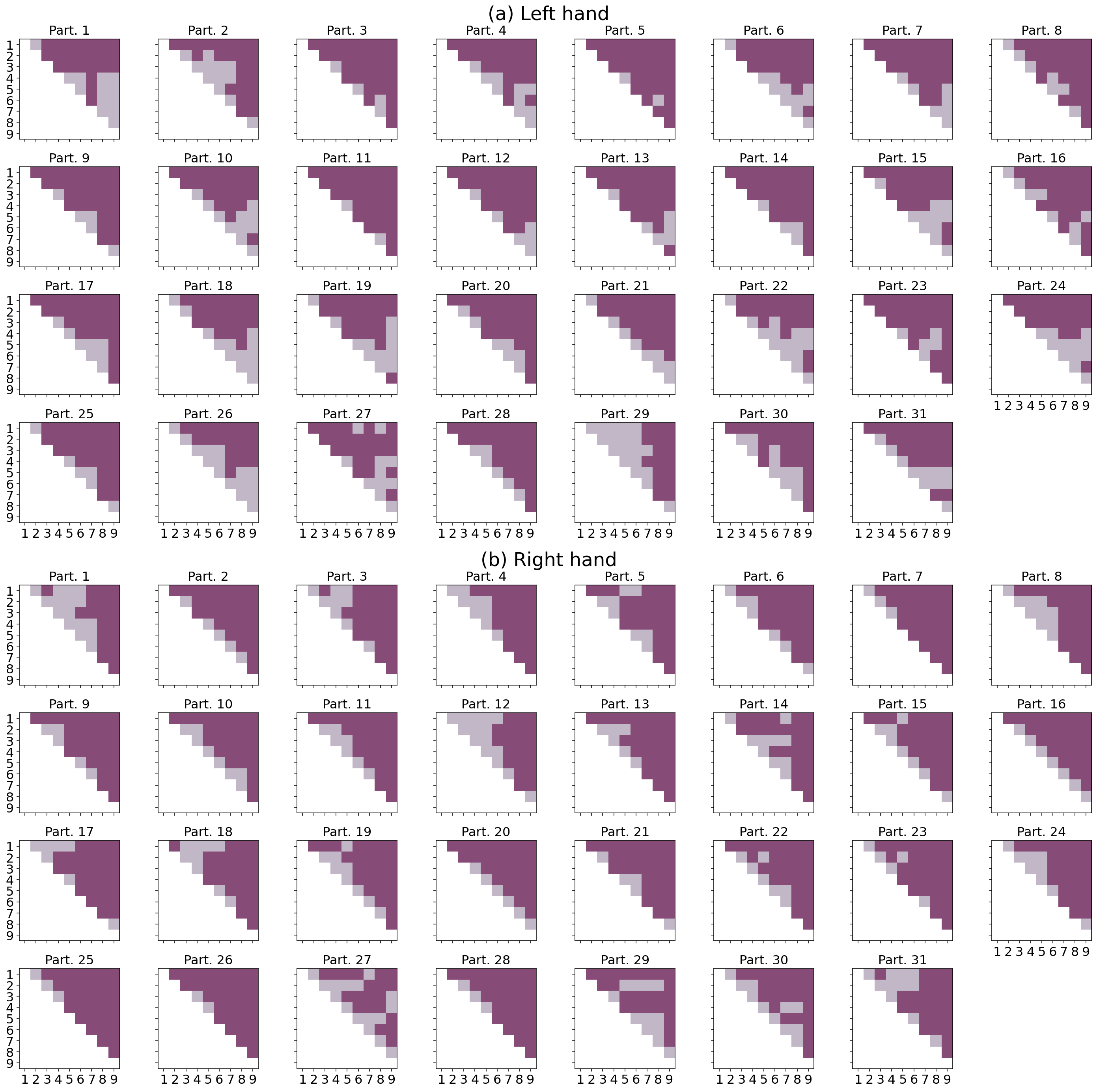}
	\caption{Post-hoc pairwise comparisons between all tasks (1--9): Significant differences between tasks for all participants: combined static property x deflection with dynamics properties duration and skewness. Top: left hand. Bottom: right hand. Dark colors illustrate significant differences between the means of the respective task numbers ($p<0.05$), while light colors indicate that there was no significance in the test.}
	\label{fig:pairwisePart_comb3altern}
\end{figure}

\begin{figure}
	\centering
	\includegraphics[width=\linewidth]{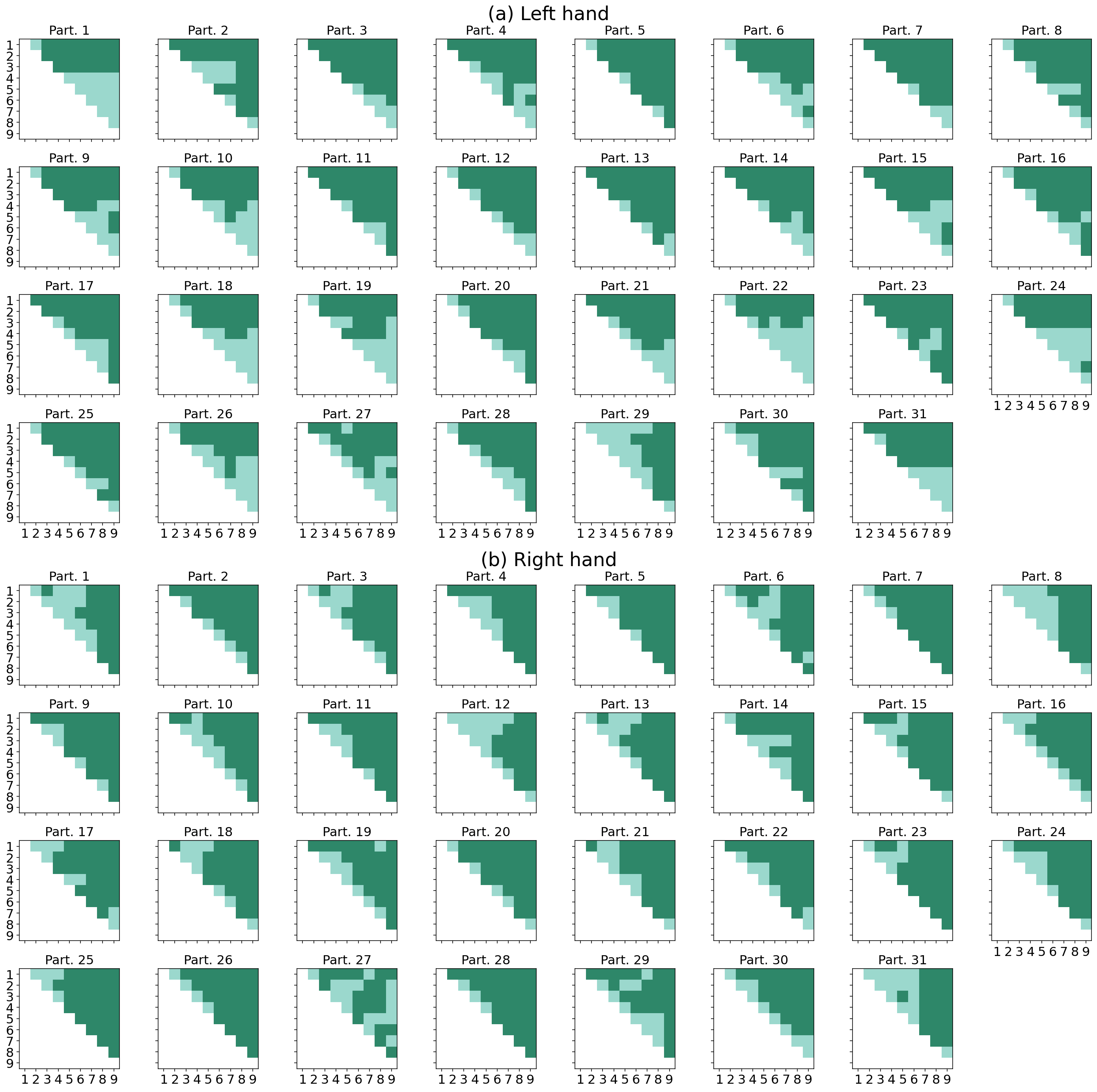}
	\caption{Post-hoc pairwise comparisons between all tasks (1--9): Significant differences between tasks for all participants: combined static property angle of fitted plane with dynamics properties maximum velocity and skewness. Top: left hand. Bottom: right hand. Dark colors illustrate significant differences between the means of the respective task numbers ($p<0.05$), while light colors indicate that there was no significance in the test.}
	\label{fig:pairwisePart_comb3main}
\end{figure}

\begin{figure}[H]
	\centering
	\includegraphics[width=0.4\linewidth]{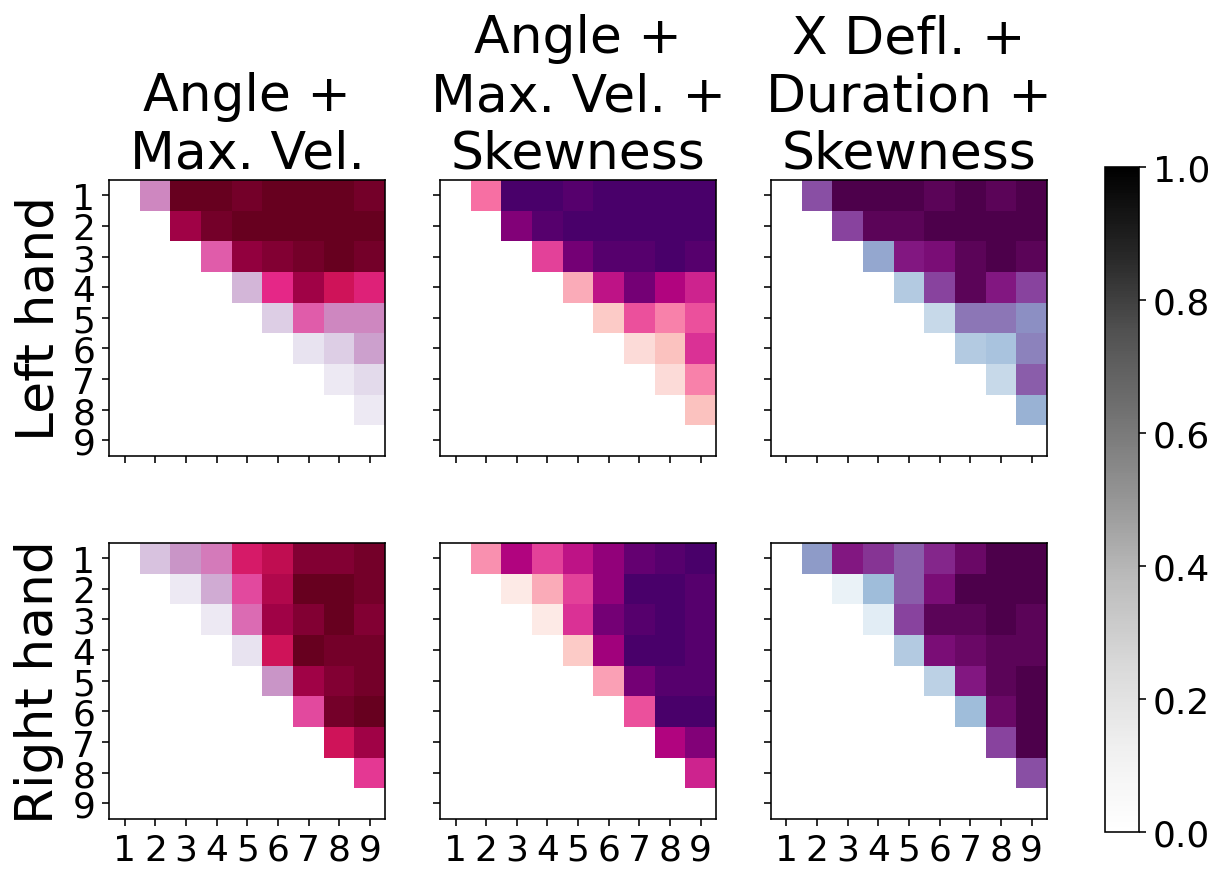}
	\caption{Average of post-hoc pairwise comparisons for combinations: For the combined measure, the mean of the binary significance results ($p<0.05$) of all right-handed participants (EHI$\geq$40) was calculated to reveal insights into inherent structures. The darker the color, the higher the proportion of persons with significant differences between the particular targets. Top: left hand. Bottom: right hand.}
	\label{fig:pairwisePartAVGcomb}
\end{figure}

The statistically significant separability could further be increased when additionally including a third property. Examinations showed that the combination of the static property angle or x deflection with the dynamics property of maximum velocity or duration could be augmented by a dissimilar dynamics property, namely the skewness, for achieving separability ratios of averaged 74.3\% for the main measures and averaged 76.4\% for the alternative measures. The case of the highest values reached (alternative measures plus skewness) is depicted in \cref{fig:pairwisePart_comb3altern}, while for comparison, \cref{fig:pairwisePart_comb3main} shows the combination of angle, maximum velocity, and skewness. Again, an averaged plot (mean of all right-handed participants) for the significances is given in \cref{fig:pairwisePartAVGcomb}. These plots confirm that by combining selected measures, the highest separability can be achieved between the more ipsilateral targets and the rest.

 \section{Discussion}\label{discussion}
To our knowledge, the presented work is the first to analyze human movements of three-dimensional transport tasks in a direction-varying center-out setup with particular focus on variability. Such variability is assumed to constitute from different quantities evolving around regularities, while the variability itself is also subject to regular patterns. In the following, we review observed stereotypical structures, both for the averaged behavior as well as for the courses of variability measures, after discussing general observations.

\subsection{Planarity}
Although it is common ground that many primitive motions are planar with regard to the hand position, the definition of planarity is not unified and requires quantification. In this study, torsion is used as the criterion for movement planarity.

In previous work, reaching trajectories were created by an attractor dynamics approach in configurations with and without obstacles\cite{rano_modelling_2013,bernstein21}. It was shown that attractor dynamics recreated the expected difference in planarity for different kinds of movement, as the introduction of an obstacle increased the torsion by a factor of around $25$. Although this simulation can give insights into the concept of motion, the values that constitute a realistic movement have to be determined by measurements from human participants. 

In the present study, a median torsion of the trajectories during the travel phase of \SI{0.052}{\per\cm} was determined. The numbers were in accordance with those reported in the literature (e.\,g. \SI{0.051}{\per\cm} across conditions and participants\cite{grimme_naturalistic_2012}). It could be observed that torsion is not consistent among targets. Especially, the furthest contralateral targets seem to feature a higher torsion than the other ones.

This measurement gives a quantification of torsion which can serve as a reference to create realistic movements in robotics or possibly to be able to determine deviations from the usual range as a sign of pathological movement.

\subsection{General Positional Properties}
For most targets, the movements exhibited a straight progression in the x-y-plane with respect to the transport component. Curved properties of the overall path can be attributed to lift/descend movement components emerging in a tilted plane as demonstrated via the fitted movement planes.

Interestingly, less straight paths were found for the two outermost targets and the center target, which was evident for the majority of participants: The motion to the outermost ipsilateral target was the least straight in the x-y-plane and instead took a curved shape away from the participant, which could be interpreted as an escape strategy. That coincided with slightly lower travel phase torsions of the movements towards these ipsilateral targets (and for the center target). As torsion is independent of the plane rotation, this could indicate that the plane in which the movement is performed has changed. The finding that the movement planes of these targets showed the highest absolute angles underlines that parts of the lift/descend motion occurred in the x-y-plane.

For the opposite (contralateral) side, a potential second escape strategy that leaned towards the body was additionally observed. Here, the torsions showed slightly higher averaged values, which could indicate that the property of straightness is not moved to another plane, but is reduced due to constrained overall planarity. This goes along with intermediate fitted plane angles for these targets, so that the lift/descend influence is limited. Supposedly, participants randomly chose between both possible strategies for the subjectively uncomfortable targets on this side.

For these different behaviors, we assumed that they could be caused by constraints from the body, which have to be further analyzed with regard to limb and joint coordination. Inspecting the left-handed participant, the left hand movements exposed an identical pattern (i.\,e., not mirrored). However, the right hand movements of the left-handed participant showed a rather symmetric structure (same potential escaping strategy on both ends), which could indicate that not only body constraints played a relevant role, but also neurological coordination patterns.

\subsection{General Dynamics Properties}
Transport velocity profiles were bell-shaped and could later be analyzed with regard to symmetry properties. By trend, they showed a positive skewness for the right-handed participants at both hands. Surprisingly, the left-handed participant mainly showed negative skewness values at both hands. This could mean that right- and left-handedness seem to differ not only in positionally mirrored patterns, but also in the generation of dynamics. The right-handed seem to accelerate faster than they decelerate, while the left-handed accelerate slower.

Higher absolute values of velocity skewness seemed to also go along with higher velocities. This could indicate that reaching higher velocities by higher acceleration was compensated for by slower deceleration in order to balance this kind of potential overshooting to establish some kind of isochrony. It supports that nominal trajectories to the outermost ipsilateral and to the diagonal contralateral targets -- potentially requiring reduced processing and causing less metabolic costs -- might be more easily generated than towards the remaining targets, as lower velocities and lower acceleration peaks (skew) would have to be produced.

Furthermore, the transport during the travel phase presented a nearly linear position course over time. A high degree of linearity of the position course leads to a broad bell shape of the transport velocity. Deviations seemed to be related to a flattened position course at the end (right-handed participants) or start (left-handed). The averaged pattern over targets approximately matched the negated course of the velocity skewness over targets. The higher the skewness, the higher was the y-position deviation from linearity over time. 
There was a very low variance of regression coefficients particularly at the outermost ipsilateral target. This variance reduction might be attributed to a higher degree of dexterity when the hand did not have to pass the body, indicating a faster formation of a nominal trajectory due to a potentially easier movement. However, the skewness showed no such variance reduction. This could mean that this nominal trajectory (signified by low variance) might only be neurally formulated in positional terms. Considering now the means instead of variances, higher linear regression coefficients (and smaller absolute skewness values) occurred at the outermost ipsilateral target, and at the intermediate tasks between the center and the contralateral target. This side-opposed, non-symmetrical structure could mean that these two groups of targets (diagonal contralateral and outermost ipsilateral) were more easily reachable than the remaining ones. This could appear because these particular movements were exerted closer to the body, reducing joint space variability, while the body itself still did not impose an obstacle (as it could be the case for the outermost contralateral target). It seemed that the higher the regression coefficients (closer to linearity), the more reduced was their variance, which supports the hypothesis that linear position transport relationships over time are easier to adapt to in the sense of nominal transport position courses.

Travel phase durations did not differ substantially, which could supposedly indicate local isochrony if deviations were mainly attributed to random factors. The minor pattern of slightly higher durations towards targets on the opposite side of the body might be related to the arm having to marginally maneuver and pass by the body to contralateral space, whereas in free choice scenarios the other hand would have been utilized depending on individual kinematics preferences of laterality. When looking at the overall movement duration, this tendency seemed to be even higher, which means that it did not get compensated through the other movement phases. Thus, no global isochrony across target direction could be determined. To compare, a previous study examined the strategy of hand selection in a 3D reaching task to seven objects in a row\cite{stins_kinematic_2001} and stated that the strategy depended on target position, hand preference, and precision constraints.  \subsection{Variability}
When examining the proposed measures of movement variability in the trajectory data from the presented movement task, specific patterns could be made visible. It was shown how the differences between the targets could be fit by polynomials to model motion direction. When quantifying variability, the differences between targets were significant to a particular extent. 

The proposed measures for movement variability were evaluated with respect to their differentiation capability. ANOVA showed that both factors participant and task, as well as their interaction, had a significant effect on each quantity. While for the fitted plane angle, the largest overall effect was described by task, for the other measures the largest effect came from the factor participant. Additionally, the velocity properties start and maximum velocity particularly showed strong effects stemming from the task. The effect of participant-task-interaction was the lowest (still medium) for amplitude. The lowest effect (medium) coming from task was observable for skewness, following amplitude (also medium).

It could be concluded that the angle plays the main role in task differentiation, followed by the maximum velocity. This led to the assumption that the combination of angle and maximum velocity might bring up the highest differentiability of tasks.This was confirmed by the separability ratios, see \cref{tab:ratios_comb}.

For all measures, the simple main effects analyses showed significance for the effect of participant. The measure of the fitted plane angle led to no case without significance in the simple main effects of task. The maximum velocity showed one case without any significant effect of task, while the start velocity yielded two cases. The numbers were higher for amplitude and skewness.

It is up for future studies to confirm whether a combination of the individual variability measures with the highest effect on the factor participant -- namely amplitude and maximum velocity -- also leads to the highest differentiation performance between participants. In previous work, we already used a data-driven approach for person classification\cite{icnr2024}.
 
Selected patterns in variability measure structures are emphasized in the following:

\begin{itemize}
\item For the right-handed participants, the two outermost ipsilateral targets showed more distinctive angles of fitted planes. For the left-handed participant, this observation seemed to be mirrored.
\item For the right hand movements of the right-handed group, the maximum angle was reached for movements towards the center target; this was mirrored for movements of the left hand with the maximum negative angle. For the left-handed participant, there seemed to be no such assessment.
\item Also, the contralateral movements exposed a (less prominent) pattern regarding amplitude and angle, although they took place on a plane of roughly 0° on average.
\item As for the positional course in the lift/descend plane, both for the left-hand and the right-hand movements, intermediate amplitudes were typically exerted for the outermost and the center targets. Higher amplitudes (with slightly higher variance) could be seen for intermediate contralateral motion, and lower amplitudes for intermediate ipsilateral motion. 
\item On average, higher amplitudes were found for the movements on the less preferred side. Higher velocities (travel phase start and maximum) could be reached when there were no high lift/descend deflections necessary, i.\,e., at lower amplitudes. In contrast to the transport component quantities, which had a reduced variance at intermediate contralateral targets, the lift/descend position component (amplitude) seemed to expose a slightly increased variance, and vice versa. This could mean that converging to a nominal trajectory in the transport domain could have been easier for intermediate contralateral space, while it was easier for intermediate ipsilateral space in the lift/descend domain. Possibly, to reach the targeted precision, feedback control mechanisms could have become increasingly relevant in intermediate contralateral space for the lift/descend domain to adjust time or path, leading to higher amplitudes and durations.
\end{itemize}

To an extent, the pairwise Tukey HSD tests could reveal significance in such patterns. In general, the determined $p$ values, which were then translated to binary representations, should only be interpreted as guidelines that can support in exposing potential tendencies of the underlying motion principles.

From the tests, the averaged proportions of all pairwise comparisons that yielded significant differences for each trajectory variability measure are shown in \cref{tab:ratios_single}. These confirmed the conclusions from the main effects analyses. Additionally, \cref{tab:ratios_comb} presents combinations of the most promising single measures.

For the velocity measures, the transport component carried the most differentiability information, except in the case of the travel phase end velocity, which in general showed the lowest extent of separability, possibly even attributed to random effects. The observation that the transport component generally captured more information than the lift/descend component indicates that the motion to lift (and descend) the object was the same or at least similar between the targets, while the transporting motion encoded the directional information. Possibly, the lift/descend component would help to differentiate between objects, e.\,g. object weights, or even participants. Also, the finding that the total velocity exposed a lower separability than the sole transport velocity could indicate that the lift/descend velocity introduced random factors which counteract the direction information.

Moreover, it turned out that the combination of travel phase start velocity and maximum velocity could also reach 53.6\% separability on average. Since the difference between two velocities characterizes the averaged slope and thus acceleration as derivative, this could mean that higher derivatives could carry further information on significant distinguishability. However, higher-order derivatives are more prone to fluctuations due to measurement noise, reducing robustness.

\begin{table}[t]
	\centering
	\begin{tabular}{@{}llcc@{}}
		\toprule
		Property & & Left hand & Right hand \\ \midrule
		Angle of fitted plane      				& 	 & 49.3      & 53.9 \\
		Deflection in x-direction				& 	 & 48.8      & 53.1 \\
		Amplitude                				& 	 & 17.2      & 24.0 \\
		Skewness            					& 	 & 19.2      & 22.7 \\
		TP start velocity & (total) 	  	 & 30.4 	 & 25.1 \\
		& (transport) 	 							 & 38.4      & 33.0 \\
		& (lift/descend) 							 & 12.5 	 & 19.3 \\
		TP end velocity 	& (total) 		 & 7.5 	     & 7.3 \\
		& (transport)    							 & 7.2	  	 & 7.3 \\
		& (lift/descend) 							 & 6.1 	     & 11.1 \\
		Maximum velocity 			& (total) 		 & 42.7 	 & 43.3 \\
									& (transport) 	 & 43.7	     & 43.8 \\
									& (lift/descend) & 11.6	     & 18.4 \\ 
        Duration measure						& 	 & 44.7      & 45.2 \\
        \bottomrule
	\end{tabular}
	\caption{Separability ratios of single measures [\%]. \textit{TP} designates travel phase.}
	\label{tab:ratios_single}
\end{table}

\begin{table}[t]
	\centering
	\begin{tabular}{@{}lcc@{}}
		\toprule
		Combined properties & Left hand & Right hand \\ \midrule
		Angle + Amplitude         & 55.2      & 63.9       \\
		Angle + Skewness     & 57.1      & 62.0       \\
		Angle + TP start velocity (transport) & 67.6      & 66.6       \\ 
		Angle + Maximum velocity (transport) & 68.7      & 71.0       \\ 
		Angle + Duration measure &   70.3    &  72.2      \\ 
		Deflection in x-direction + Maximum velocity (transport) & 70.3      & 72.5       \\ 
		Deflection in x-direction + Duration measure &  71.2     & 74.0       \\ 
		Maximum velocity (transport) + TP start velocity (transport) & 54.8      & 52.4       \\ \midrule
        Angle + Skewness + Maximum velocity (transport)          & 72.8      & 75.7      \\
        Angle + Skewness + Duration measure   & 74.4      & 76.4       \\
        Deflection in x-direction + Skewness + Maximum velocity (transport)   & 74.2      & 76.9       \\
        Deflection in x-direction + Skewness + Duration measure   & 74.9      & 77.8       \\
        
        \bottomrule
	\end{tabular}
	\caption{Selection of the separability ratios of combined measures [\%]. \textit{TP} designates travel phase.}
	\label{tab:ratios_comb}
\end{table}

Speaking generally for the combinations of two, the presented trajectory measures capture the variability of movement in the context of the dataset from the task significantly up to 72.6\% (combination of static and dynamic property). Typically, the ipsilateral targets can be significantly differentiated from the remaining ones.

This means that the greatest extent of information with regard to the selected measures seems to be mainly provided by the ipsilateral tasks. This is plausible since these are the movements which would usually be performed by the respective hand. To describe a single person's movement profile reliably, the focus should be on those tasks. In the context of representing the characteristics of such motion in a generative movement model, this aspect is of high relevance. Nevertheless, also the non-significantly differentiable targets hold valuable information when considering the proposed polynomial fits.

An additional increase of the separability ratio could be achieved when further including the velocity skewness. Then, up to 77.8\% could be reached.

Interestingly, for the single measures, the angle provided higher separability ratios than its alternative (x deflection). However, in the combinations, the alternative measure was preferable. For the dynamics quantities, the alternative measure duration was preferable both as a single quantity as well as in combinations. This means that the duration seems to encode further task separability information than the velocity measures.

The test on variance homogeneity across movements to differing targets of single participants revealed no significant difference between the variances for most of the trajectory measures. Depending on the measure, differing participants stand out from this observation. However, no systematic pattern was found. Deviating variances might be attributed to random effects in the measurements, particularly for those measures in which, averaged over hands, only up to five participants showed heteroscedasticity. On the contrary, the alternative measure of x deflection exposed nine participants without homoscedasticity, so that the suitability of this measure for further stochastic analysis or simplified modelling is limited.

In place of or in addition to the rotation applied to the data, time series alignment algorithms like Dynamic Time Warping (DTW) or Longest Common Subsequence could have been made use of. However, when solely using techniques such as DTW, the intrinsic location and direction information of the trajectories could not be controlled for, since the underlying optimization specifically regards time alignment. When applying time alignment after rotating, the similarity between the multitude of measured trajectories could have been determined at discrete time steps (and cumulated for an overall measure). Nevertheless, our approach was to characterize every single trajectory by interpretable overall features which are easily transferable to other movements and studies. With that, we implemented and demonstrated how movement-based measures rather than instance-comparison-based quantities can be utilized to examine variability.

\subsection{Limitations}
The results of the present study and the implications are subject to several limitations, of which the main ones will be described in the following.

In comparison to studies with more participants, our presented EHI distribution seems to feature a higher proportion of ambidextrous and less strong right-handed individuals (see, for example, Packeiser et al. 2020\cite{packheiser_large-scale_2020}, Fig. 1 (B), for the EHI distribution of 1554 participants). In case of noticeably ambidextrous replies to the EHI, we assured ourselves that the participant understood the questionnaire phrasing correctly. Indeed, several participants stated that they can easily switch hands or that playing a musical instrument or specific sports activities led to a facilitation in using the non-preferred hand. Consequently, we assume that the found deviations from the expected distribution represent the real conditions. Considering that there was only one strong left-handed participant, the expressiveness about left-handedness in this study is limited, although it might represent tendencies.

To minimize potential sources of error, the optically measured data from the utilized dataset were chosen instead of the IMU-based data, which would have been more prone to measurement noise. Also, the trajectories included in the analysis were manually checked for plausibility. Particularly, this was the case for the individually rotated trajectories where alignment errors had to be excluded.

The movement data considered in this study originate from a simplified and constrained experimental center-out setup. Under these experimental conditions, and in the absence of predictive validation, the proposed metric has not been evaluated in classification tasks or real-world applications. Consequently, its applicability to natural human movement remains uncertain.
 \section{Conclusion}
To our knowledge, this study is the first to systematically analyze three-dimensional human transport movements in a task-varying center-out setup. The main outcome demonstrates that characteristic patterns of movement variability and trajectory structure can be robustly quantified across individuals and tasks, extending established 2D findings into 3D space.

A key result is the identification of mirrored laterality effects between left and right hand movements, with generalized ipsi- and contralateral target patterns -- although handedness expressiveness was limited by participant distribution. Classical kinematic features such as bell-shaped velocity profiles and local isochrony were largely preserved in 3D, while overall durations showed subtle deviations, likely reflecting biomechanical constraints. It could be seen that the right-handed participants were characterized by mainly positive skewness values for both hands. On the contrary, for the left-handed participant, skew was slightly negative, indicating that laterality may affect not only spatial movement patterns but also movement dynamics. Path straightness was generally maintained except for the outermost and center targets, where changed behavior interpreted as escape strategies emerged -- manifested as curved trajectories in altered movement planes -- suggesting adaptive responses to spatial constraints.

Most notably, quantitative analysis of trajectory variability revealed that certain measures -- especially the angle of the fitted movement plane -- provided strong differentiation between tasks (up to an average of 53.9\% separability for the right hand), particularly for ipsilateral targets. This suggests these features are highly informative for characterizing individual movement profiles in 3D space. In contrast, other measures such as amplitude contributed less to task differentiation, but nonetheless may still encode relevant inter-individual differences.

From the combinations of single variability measures, the highest target separability could be reached for the combination of a static property, in particular the fitted plane angle, with a dynamic property such as maximum velocity, leading to a separability ratio of over 70\%. Extending this by the velocity skewness as a further dynamics measure, up to 77.8\% was reached for one hand. In a future modelling study, the identified quantities will be the focus of being reproduced to generate specific movement profiles.

Although mean movement patterns varied across targets, within-subject variance was largely consistent across directions for most measures and participants. This suggests that individual movement behavior is not only direction-dependent but also internally stable. Such subject-specific movement patterns may provide a useful basis for future generative models of healthy movement and for quantitative comparisons in clinical or rehabilitative contexts.

Overall, our results show that well-chosen measures generalizing the whole trajectory into single quantities capture meaningful regularities in both average behavior and variability structure during naturalistic 3D reaching tasks. These insights lay important groundwork for future modelling of healthy motor control as well as applications in robotic motion or clinical assessment of pathological movement variability.

\section*{Acknowledgements}
This work was supported by the Ministry of Economics, Innovation, Digitalization, and Energy of the State of North Rhine-Westphalia and the European Union, grants GE-2-2-023A (REXO) and IT-2-2-023 (VAFES).

\section*{Data availability statement}
The data for this study were previously published as a Data Descriptor in Scientific Data and are available via the Open Science Framework (OSF)\cite{handmotioncatalog}.

\section*{Additional information}

\subsection*{Declaration}
All methods were performed in accordance with the relevant guidelines and regulations, such as the Declaration of Helsinki. The procedures involving human participants were approved by the Ethics Committee of the Faculty of Medicine at the Ruhr University Bochum (registration number 21-7217). Each participant was informed in advance about the experimental process as well as the planned publication of the study results and provided written consent. 

\subsection*{Competing interests statements}
The authors declare no competing interests.

\end{document}